\documentclass[11pt]{article}

\usepackage[a4paper,margin=27mm]{geometry}
\usepackage[T1]{fontenc}
\usepackage{lmodern,amsmath,amssymb,amsthm,booktabs,graphicx,microtype,verbatim}
\usepackage[hidelinks]{hyperref}
\newtheorem{theorem}{Theorem}
\newtheorem{lemma}{Lemma}
\newcommand{\rep}{\operatorname{Repeat}}
\newcommand{\cat}{\operatorname{Concat}}
\newcommand{\leaf}{\operatorname{Leaf}}

\title{Compressed Planning for In-Place Interval Relocation: Unit Write Amplification and Bounded-Scratch Parallelism}
\author{Naoki Shibata\\Proof of Search K.K.}
\hypersetup{pdftitle={Compressed Planning for In-Place Interval Relocation: Unit Write Amplification and Bounded-Scratch Parallelism},pdfauthor={Naoki Shibata}}
\date{}
\begin{document}
\maketitle

\begin{abstract}
In-place interval relocation asks for the effect of simultaneous copies
within one array. Source intervals are pairwise disjoint, as are destination
intervals, but the two families may overlap. Our schedules write only to destinations in the array and
read only within the specified source and destination intervals. A disjoint temporary buffer is called scratch.
We represent dependencies between individual positions by paths shared across intervals.
We close open paths with artificial edges that require no writes.
We prove that shortening the intervals in batches preserves the requested moves.
The basic schedule (Cycle) follows the resulting cycles. It writes each
moved unit once, leaves all other positions unchanged and needs only
constant private storage per active cycle. Its sequential execution time,
including traversal of the compressed plan, is linear in the volume moved. Write amplification divides
the volume written to the array and external scratch by the volume to move.
Private temporaries and GPU workgroup-local stores are excluded. Cycle attains the minimum ratio of one.
For $R$ input intervals with maximum length $L$ after merging adjacent translations, the dependency graph has
$P=O(R^2\log(1+L))$ records and takes $O(R\log(1+R)+P)$ time to construct.
Multiplying all offsets and lengths by the same positive integer preserves the graph structure. An edge at a given position in a path can be
located in $O(R\log(1+L))$ time without expanding the preceding edges.
We compile the graph into a program of contiguous moves and strided loops.
Two bounded-scratch variants trade extra writes for wider transfers.
Snapshot saves the first source of every remaining path at once and writes
each moved destination once. When sources and destinations cover the
same positions, Reuse processes successive path slices in the same buffer by
allowing intermediate writes to the array.
When exchanging two blocks whose lengths are consecutive Fibonacci
numbers, Snapshot used nearly
the same number of contiguous copies as a specialized block rotation and wrote
about one third as much logical data, including scratch.
On an RTX 5060 Ti, our Vulkan implementation used at most 1~MiB of
external scratch and outperformed full snapshot relocation in all 29
cases moving about 4~GB each. From submission to completion,
logical relocation throughput reached at least 95\% of contiguous
copy throughput in 12 cases,
including all three layouts derived from Vulformer traces (98.7--99.3\%).
\end{abstract}

\section{Introduction}
Consider five consecutive bytes initially containing \texttt{ABCDE}.
Move the first two bytes to positions 3 and 4 and the next two bytes to
positions 0 and 1, numbering from zero. Both requests refer to the original
contents. Position 2 has no incoming request and must keep its value.
Writing each request as $(\text{source},\text{destination},\text{length})$,
the input and required result are
\[
  \bigl(\texttt{ABCDE},\ \mathcal M=[(0,3,2),(2,0,2)]\bigr)
  \quad\longmapsto\quad \texttt{CDCAB}.
\]
Moving \texttt{AB} first destroys the original \texttt{D}. Moving
\texttt{CD} first destroys \texttt{AB}. Neither order of the two whole
requests works.

\paragraph{What one move guarantees.}
Let $D$ point to the first byte of the array. The primitive $\texttt{MEMMOVE}(D+d,D+s,\ell)$ copies the range starting at
$D+s$ to the range starting at $D+d$ as if all $\ell$ source bytes had been
read before any destination byte was written. This permits overlap within
one move. For example, $(0,1,4)$ on \texttt{ABCDE} produces \texttt{AABCD}
in one call. The overlapping ranges would violate the precondition of
\texttt{memcpy}. In our two-request example even an overlap-safe primitive
cannot protect a source needed by a later call. The planner must choose
both where to split the requests and in what order to run the pieces.

\paragraph{Planning.}
We call the array contents the \emph{payload} and the array itself the
\emph{managed region}. A separate buffer for saving values temporarily
is \emph{scratch}. The planner reads the interval list and the scratch budget without
examining the payload. With the list $\mathcal M$ above and zero external
scratch, the dependencies form one path
\[
   2\longrightarrow0\longrightarrow3\longrightarrow1\longrightarrow4.
\]
Position 4 is safe to overwrite immediately. Traversing the path
backward gives a program $\Pi$ of four moves. We thus obtain
\[
 \operatorname{BuildPlan}\bigl([(0,3,2),(2,0,2)],0,[\,]\bigr)=\Pi.
\]
The arguments are the moves, the capacity of scratch and a list of
stopping thresholds. The empty list requests no intermediate stages. The middle column below is the entire output program in execution order.
The first column identifies the input request that supplied each piece.

\paragraph{Execution.}
The executor takes $\Pi$ and the initial array. The right column shows
its state after each instruction. The original \texttt{B} reaches position
4 before position 1 receives \texttt{D}.
\begin{center}
\begin{tabular}{@{}lll@{}}
\toprule
Input request & Instruction in $\Pi$ & Array after execution\\
\midrule
$(0,3,2)$ & \texttt{MEMMOVE(D+4, D+1, 1)} & \texttt{ABCDB}\\
$(2,0,2)$ & \texttt{MEMMOVE(D+1, D+3, 1)} & \texttt{ADCDB}\\
$(0,3,2)$ & \texttt{MEMMOVE(D+3, D+0, 1)} & \texttt{ADCAB}\\
$(2,0,2)$ & \texttt{MEMMOVE(D+0, D+2, 1)} & \texttt{CDCAB}\\
\bottomrule
\end{tabular}
\end{center}
Thus $\operatorname{Execute}(\Pi,\texttt{ABCDE})=\texttt{CDCAB}$.
Every destination is written once. The same plan works for any initial
contents with this layout. Replacing every byte by a block of $q$ bytes
scales the offsets and lengths by $q$ and still takes four moves.
A scheduler that saves whole source records before issuing one move per
record would have to save at least $2q$ bytes.

\paragraph{Planning from intervals.}
A memory allocator facing a nearly full memory pool can describe a large
relocation with few intervals. Expanding every interval into single units
would expose the dependencies, but finding a schedule could then cost as
much work as moving the payload. We ask how much of the schedule can be
constructed directly from the interval description while retaining the
one-write guarantee.

In Vulformer, a language model inference engine, buffer maintenance
can run while inference updates other ranges of the same memory pool.
Suppose two blocks exchange positions while inference writes a third
block between them. Even reading all three blocks into a temporary
buffer would conflict with those writes. If inference only reads the middle block, a concurrent read is safe.
Our schedules avoid both reads and writes to that block, so the caller
need not distinguish these cases.

Our planner adds \emph{virtual edges} that connect path ends to starts
for analysis only. They never cause a write. It then shortens a pair
of ordered interval lists while recording the paths through positions
removed from the lists. This is interval exchange induction. We
accelerate it by grouping consecutive steps. It records translations, concatenations and
repetitions in a directed acyclic graph (DAG). Section~4 constructs this
graph and compiles it into an executable program. Section~5 proves the
write bound and linear execution time, bounds the size and depth of the graph and shows how to
locate an edge by its zero-based position (rank) on a path. The distinction matters when a short graph
describes a long path. At the other extreme, an input already listing
individual bytes need not admit further compression.

\paragraph{Three ways to execute the same requests.}
A \emph{closed} layout has the same set of source and destination
positions. Otherwise the layout is \emph{partial}, as in the opening
example. The start of a path is the source of its first edge. Executing a path
backward postpones the read of this source until the last step.
\emph{Cycle} continues the reduction until only cycles remain. It breaks
each real cycle by holding one value privately and moving the other
values backward around the cycle. A virtual edge already provides a
place to start without a save.
\emph{Snapshot} stops when the remaining path starts fit in scratch.
It saves all those starts before executing the paths backward.
\emph{Reuse} can stop earlier on closed layouts. It borrows the same
scratch space for successive slices of paths and leaves pending values
at managed positions for later stages. This can write a position more
than once. Section~6 gives both variants and Section~7 shows how to
combine adjacent copies. Section~8 compares their costs. Section~\ref{sec:gpu} explains how the GPU executes dependent copies within a lane and batches independent operations across workgroups.
Section~\ref{sec:device} compares GPU relocation with a full snapshot and a single copy.
We formalized the main correctness and complexity arguments of
Sections~5--7 in Lean~4. Appendix~\ref{app:lean} relates the formal
statements to the proofs below and explains their scope.

\section{Related work}

\paragraph{In-place reconstruction and communication.}
Burns, Stockmeyer, and Long study in-place reconstruction from version differences, including dependencies among copy operations and methods of eliminating cyclic conflicts \cite{burns}. Their general setting permits source data to be referenced in ways that are excluded by our injective relocation model. Hofmann and R\"unger address in-place irregular all-to-all communication with limited auxiliary memory \cite{hofmann}. These works establish the importance of dependency management and bounded auxiliary storage. Here we restrict the mapping to disjoint source and destination families of equal corresponding lengths, and exploit the resulting interval structure to represent complete cycles rather than to enumerate individual copy dependencies or save entire conflict ranges.

\paragraph{Simultaneous assignment and compiler copy scheduling.}
An analogous dependency problem arises when a compiler translates a simultaneous assignment of register or stack values into a sequence of elementary copies. May analyzes the number of extra assignments and gives a linear-time optimum for a restricted single-variable assignment problem \cite{may}. Rideau, Serpette, and Leroy formally verify a parallel-move compilation algorithm in Coq, using temporary locations to preserve values when dependencies form a cycle \cite{rideau}. Boissinot et al. study translation out of static single assignment form and describe a minimum-copy sequentialization algorithm \cite[Section III-C, Algorithm 1]{boissinot}. Copies whose destinations no longer contain needed values can be emitted first; when a cycle also has an outgoing tree, an existing destination may preserve a value instead of requiring an extra temporary. Thus reverse dependency ordering and the use of one saved value per isolated cycle are established principles. In our injective model, there is no duplication of source values, so these trees reduce to directed paths and the nontrivial closed cycles are isolated.

An important difference is the granularity of the input. Rideau et al. explicitly consider overlapping register and stack locations in their Section 8; their correctness result for the unmodified algorithm requires source and destination locations to be identical or to occupy disjoint regions, excluding partial overlap between them. Our source and destination families are each internally disjoint, but a source range may overlap several destination ranges in arbitrary proper subintervals. A direct application of scalar parallel-move scheduling after expanding all ranges into individual transfer units therefore loses the compactness of the interval input. Our compressed planner addresses this cost by describing long dependency paths and cycles without first expanding their individual edges.

\paragraph{In-place permutation.}
In-place permutation is a classical algorithmic problem \cite{fich}. Once a cycle and its starting point are known, moving values along that cycle with constant payload scratch is standard. The adjacent exchange of two blocks of respective lengths $a$ and $b$ is a rotation of $a+b$ elements. It has $\gcd(a,b)$ cycles of length $(a+b)/\gcd(a,b)$, corresponding to the Dolphin method described by Gries and Mills \cite{gries}; Shene analyzes the classical random-access rotation algorithm and proves its optimality in an element-movement model \cite{shene}. That model counts assignments to temporary values, whereas our logical memory-write metric excludes private temporaries. For two adjacent blocks, our planner reproduces this known cycle structure, and the interval induction is the Euclidean algorithm. For general interval lists and partial permutations the rotation formula no longer identifies cycle boundaries.

Gries and Mills also describe successive swaps~\cite[Section~3, Algorithm~(3.4)]{gries}. Their algorithm exchanges equal-sized sections at the outer ends of the unresolved rotation. Our specialized rotation routine, \emph{Rotate}, swaps equally sized portions on opposite sides of the boundary in small contiguous chunks (tiles), then finishes with a buffered shift once the shorter side fits. Both reduce the lengths by subtraction. Reuse instead follows paths in an induced interval mapping. It finalizes path interiors and passes the remaining endpoint translations to the next stage. The two schedules agree on the equal-block test but can differ even for two unequal blocks (Table~\ref{tab:account}).

\paragraph{Interval exchange and compressed orbits.}
An interval exchange permutes adjacent intervals by translation, keeping the order within each interval. The first return to a set is the next visit to that set after at least one step of the permutation. The two-row representation and elementary induction belong to the theory of interval exchange transformations \cite{rauzy,zorich}. Rauzy induction reduces an interval exchange to its first-return map on a smaller interval; symbolic return words record successive branch compositions \cite{surfacedynamics}. Agol, Hass, and Thurston give a polynomial-time orbit-counting algorithm for interval pairings whose endpoints are specified in binary \cite{aht}; discrete interval exchanges have also been studied from the standpoint of orbit counts \cite{lapointe}.

Of particular relevance, I and K\"oppl use accelerated induction on an interval exchange obtained from the inverse of the last-to-first (LF) mapping of a run-length-compressed Burrows--Wheeler transform \cite{ik}. Their Lemma~12 describes first-return words, Lemma~19 batches repeated passes with the same quotient as our Section~\ref{sec:acceleration}, and Lemma~20 bounds the number of phases by $O(d\log n)$ for $d$ interval labels and text length $n$. We use this established acceleration principle. Their weighted data structures compute string-index queries rather than an address-executable relocation plan. We adapt the symbolic composition to retain affine offsets and explicit repetition nodes, and subsequently use it to choose the granularity of relocation.

Compressed orbit descriptions also have precedents in computational topology. \v{S}tefankovi\v{c} constructs compressed crossing sequences for connected curves \cite{stefankovic}; Erickson and Nayyeri's Theorem~4.8 constructs a straight-line program describing components of a reduced normal curve in $O(n^2\log X)$ time, where $n$ counts triangles and $X$ counts crossings with their edges \cite{erickson}. They also discuss the earlier $O(n\log X)$ bound for a connected curve. The quadratic-logarithmic form of our plan-size bound therefore has a close precedent; a tighter bound for general relocation inputs is an open question in this work. The focus here is not a novel compressed-orbit principle, but an address-preserving execution representation for partial relocations and its use for exact write-volume accounting and scratch-constrained parallel execution.

\paragraph{Interval-level dependency ordering.}
Burns et al. give a constant-time cycle-cutting variant with an overall bound of $O(n\log n+\min(L_V,n^2))$ for $n$ version-difference commands and version length $L_V$ \cite[Section 4.5]{burns}. Their original problem permits repeated reads of source positions and uses replacement add commands to break dependencies; it does not measure writes to a relocation scratch region. Section~\ref{sec:bound} defines two whole-record staging policies inspired by interval dependency ordering. They adapt the idea to disjoint source and destination families with scratch accounting. They are not reproductions of the version-difference algorithm. The limited-memory communication algorithm of Hofmann and R\"unger instead uses incremental communication and compaction \cite{hofmann}; its guarantees concern auxiliary memory and communication, rather than the total logical write volume of this relocation model.

\section{Problem formulation}
\label{sec:problem}

Let $g$ be a positive transfer-unit size in bytes; all addresses and lengths are aligned to $g$. We use units of $g$ for the mathematical model and byte offsets for the executable program. The input is a list of $R$ records
\begin{equation}
  (s_i,d_i,\ell_i),\qquad 1\le i\le R,\quad \ell_i\ge 1,
\end{equation}
where $S_i=[s_i,s_i+\ell_i)$ and $D_i=[d_i,d_i+\ell_i)$ are half-open integer intervals. The $S_i$ are pairwise disjoint, as are the $D_i$, but a source may overlap one or more destinations. The required final contents satisfy
\begin{equation}
  a_{\rm final}[d_i+x]=a_{\rm initial}[s_i+x],
  \qquad 0\le x<\ell_i.
\end{equation}
The relocation must preserve all positions outside $D=\bigcup_i D_i$.
When other operations run concurrently, this means that the relocation
itself issues no stores to those positions. Other operations may change
positions outside the specified intervals. An optional, explicitly reserved scratch region disjoint from the managed data may be overwritten during execution. Both gaps and identity moves ($s_i=d_i$) are allowed. A source cannot supply multiple destinations (fan-out), multiple values cannot be combined at one destination, and byte order within each record must be preserved. All addresses refer to readable, writable storage where required.

\paragraph{Access during execution.}
\label{sec:footprint}
Let $S=\bigcup_i S_i$ and $U=S\cup D$ for the submitted list.
For every prefix of execution, let $R_a$ and $W_a$ be the sets of
managed positions read and written by the relocation so far.
We require $W_a\subseteq D$ throughout execution, including provisional
writes. A gap cannot serve as scratch even if its contents would be
restored. A source-only position can be read but never written.

Our schedules additionally guarantee $R_a\subseteq U$. This stronger
property matters when another operation writes to a gap. A different
executor may read beyond $U$ if the caller grants read access and
orders any conflicting writes. Read-only sharing requires no such
ordering between readers. We include destination-only positions in
the read bound because Snapshot may save a path start whose outgoing
edge is virtual. The bounds concern the
addresses of program loads, stores and copy operations. They exclude
metadata and separately reserved storage and impose no restriction on
hardware cache-line fills.

For example, $(0,8,4)$ and $(8,0,4)$ exchange $[0,4)$ and $[8,12)$.
Inference can update $[4,8)$ throughout the exchange. With our schedules, the caller must
order conflicting accesses to the participating ranges, reserve scratch
for the duration of its use and publish the new layout only when its
data are ready. The simultaneous-copy specification describes the final
result. It gives no atomic view of intermediate states to readers of $D$.

\subsection{What the planner returns}
\label{sec:representation}
The planner builds a graph of paths, then compiles a selected execution schedule into a program. The graph records the source and destination of each step along a dependency path. The program records the order and width of the actual copies. Both representations share subexpressions by index. The executable program can be retained after discarding the graph.

\paragraph{Dependency representation.}
The input move table is extended, when needed, by virtual records that close open paths for analysis without requiring a store (Section~4.1). A second array holds immutable path nodes. Each node describes a sequence of moves indirectly, by indices of earlier nodes or of input records. One node can represent several paths side by side. Its width is the number of such paths. The path at offset $x$ within this width is a \emph{lane}. An edge $(u,v,i)$ of that path sends the value at $u$ to $v$ under move $i$, unless $i$ is virtual. If $p$ and $q$ are indices of earlier nodes, the three record forms have the following meanings.
\begin{align*}
  \leaf(i)(x) &= [(s_i+x,d_i+x,i)],\\
  \cat(p,q)(x) &= p(x)\,\Vert\,q(x),\\
  \rep(p,o,t,k)(x) &= \mathop{\Vert}_{j=0}^{k-1}p(x+o+jt).
\end{align*}
Here $\Vert$ denotes ordered concatenation. A leaf identifies move $i$ mathematically. A repetition stores a child, an offset $o$, a signed stride $t$ and a count $k\ge1$. A count of one selects a slice. These definitions describe the sequence without allocating its elements.

A root is a node selected to describe an entire path or cycle. A complete plan lists its roots in groups of cycles sharing the same sequence of translations. Each record $(z,w,p)$ represents $w$ disjoint cycles. For $0\le x<w$, the path $p(x)$ begins and ends at $z+x$. The size $P$ counts path nodes and group records, each of constant word size. The move table is counted separately. If reduction stops early, the stage also retains active paths with their widths and root indices. Their endpoints determine the remaining moves (Section~6).

\paragraph{Executable representation.}
An array of entry indices specifies which instruction blocks to run, in order. A second array stores three kinds of instruction. Their addresses refer to the managed array, external scratch or the executor's private temporary. In executable blocks $D$ and $T$ are byte pointers to data and scratch. In set expressions $D$ denotes the destination union. \texttt{MEMMOVE} names two address spaces, their offsets and a length. \texttt{SEQUENCE} names two children to execute in order. \texttt{REPEAT} names a body and supplies a count, a base displacement, a signed stride and an optional copy width. A loop advances managed addresses while the scratch and private addresses remain fixed. A path repetition describes edges in dependency order. An instruction repetition can run them in reverse and reuse the same temporary storage. Section~\ref{sec:compile} gives the translation rules.

\paragraph{An equal-block exchange.}
Let the input records be $(0,n,n)$ and $(n,0,n)$ in bytes. The dependency representation after complete reduction has four records. Two leaves $p_0,p_1$ identify the moves. A third node $p_2=\cat(p_0,p_1)$ describes $x\to n+x\to x$. The single group $(0,n,p_2)$ covers every byte offset. The group represents all $n$ two-cycles without listing them separately.

\par\smallskip\noindent\begin{minipage}{\linewidth}
For $n=2^{24}$ and slice width $w=4096$, let $D$ and $T$ point to
the managed array and scratch buffer. Each call receives a managed
base $D_j$ for one slice and the same scratch pointer $T$. We display a
sequence by writing its instructions on successive lines.
\begin{verbatim}
    SwapSlice(Dj, T)
        MEMMOVE(T,      Dj,     w)
        MEMMOVE(Dj,     Dj + n, w)
        MEMMOVE(Dj + n, T,      w)

    REPEAT(D, T, SwapSlice, count=4096, base=0, stride=w)
\end{verbatim}
\end{minipage}\par\smallskip\noindent
Iteration $j$ calls $\texttt{SwapSlice}(D+jw,T)$.
It exchanges the ranges starting at $D+jw$ and $D+n+jw$.
Four dependency records thus describe 12,288 transfers. Changing the
slice width leaves the dependency graph unchanged.

\subsection{Write volume and transfer count}
\paragraph{Planning and write volume.}
Our first goal is to construct an executable dependency representation whose size depends on the interval description and only logarithmically on the maximum length for a fixed number of intervals. Our second goal is to execute it with minimum logical write volume. Let
\begin{equation}
 V=\sum_{i:s_i\ne d_i}\ell_i,\qquad W=W_D+W_T,\qquad A=\frac{W}{V}.
\end{equation}
Here $V$ is the volume that must move, $W$ is total logical write volume and $A$ is inclusive write amplification. The quantity $W_D$ counts writes to managed addresses and $W_T$ counts all writes to external payload scratch, including repeated writes to the same location. Volumes are in transfer units unless reported in bytes. Define ratios only for $V>0$. We exclude metadata and a constant number of private temporary values per active cycle. The executor may also use a buffer of $K$ transfer units disjoint from managed data. Every write to that buffer is charged, even if it hits in cache.

\paragraph{Storage scope on a GPU.}
The external buffer is addressable across workgroups. A second array
in GPU shared memory is visible only within its workgroup. We report
its payload capacity $K_{\rm wg}$ separately, in units per group. Thus $K=0$
permits local staging, and $A=1$ permits local stores. With $p$ groups
resident, each reserving $K_{\rm wg}$ words, their local arrays occupy $pK_{\rm wg}$
words in addition to the external allocation. The total number of
groups launched can be much larger than $p$. We exclude stores to
these local arrays from $W_T$ and describe their use in
Section~\ref{sec:hybrid}. Neither $A$ nor $K$ measures the total cost
of all storage levels.

A schedule determined by the layout must write every nonidentity destination to work for arbitrary payloads. Thus $W_D\ge V$ and $A\ge 1$. The basic algorithm in Sections~4 and~5 attains equality with $W_T=0$. This is the unit write amplification in the title. The bound on payload scratch does not include plan storage or the traversal stack.

\paragraph{Accounting for execution variants.}
A faster schedule may perform extra writes. We distinguish where they occur by reporting
\[
 E_D=W_D-V,\qquad A_D=W_D/V,\qquad
 A=1+\frac{E_D+W_T}{V}.
\]
Here $E_D$ is excess managed write volume and $A_D$ is managed write amplification. A provisional value placed at a managed address counts even if a later stage replaces it. Snapshot permits $W_T>0$ while retaining $E_D=0$. Reuse may also incur $E_D>0$. Both must satisfy $S_{\rm peak}\le K$, where $S_{\rm peak}$ is the maximum number of live buffer units. Sequential reuse can make $W_T$ much larger than $K$.

\paragraph{Contiguous transfers.}
To describe the work that these extra writes can save, let $C$ count dynamic contiguous moves touching managed memory. A managed-to-managed move counts once, even with overlap. Saving to a buffer or private word counts once, as does restoring from either. Operations wholly within temporary storage are excluded. Section~\ref{sec:program} computes $C$ without expanding the loops. We report execution time independently because the cost per move varies with length and locality.

For example, exchanging two disjoint intervals of $n$ units in slices of at most $K>0$ units takes $3\lceil n/K\rceil$ transfers. Save a slice, move its partner into place and restore the saved slice to the partner's location. Here $W_D=2n$, $W_T=n$, $A=3/2$ and $A_D=1$. All these volumes and ratios are independent of $K$, even though increasing $K$ can sharply reduce $C$. This example gives no such transfer bound for an arbitrary permutation.
\subsection{Two dependency graphs}
\label{sec:granularity}
Remove identity records for this analysis. Since each such interval occupies the same positions in both disjoint families, no other record uses those positions. Let $r$ be the remaining record count. In the \emph{record graph}, vertex $i$ denotes one complete move. Add $i\to j$ for $i\ne j$ when $S_i\cap D_j\ne\varnothing$. This edge means that the source of $i$ must be read before $j$ writes. An overlap within one record is handled by the semantics of \texttt{memmove}. Sorting each family and advancing the interval with the earlier end finds all intersections in linear time after sorting. Advancing both at a tie avoids any spurious intersection at a touching endpoint.

In the \emph{unit graph}, vertices are addresses. An edge $u\to v$ carries the original value at $u$ to $v$. Every vertex has in-degree and out-degree at most one. The nontrivial components are open paths and genuine cycles. The record graph gives a precedence order, whereas an open unit path is executed in reverse edge order.

\begin{table}[htbp]
\centering
\caption{Three layouts under zero-based addressing. Each triple is $(s,d,\ell)$. The two graphs encode different relations.}
\label{tab:examples}
\small
\begin{tabular}{lll}
\toprule
Input records & Record dependencies & Unit components\\
\midrule
$(0,1,4)$ & No inter-record edge & $0\to1\to2\to3\to4$\\
$(0,3,2),(2,0,2)$ & $1\leftrightarrow2$ & $2\to0\to3\to1\to4$\\
$(0,2,2),(2,0,2)$ & $1\leftrightarrow2$ & $0\leftrightarrow2,\quad1\leftrightarrow3$\\
\bottomrule
\end{tabular}
\end{table}

The last two rows have identical record graphs. In the middle row, the virtual return $4\to2$ used in Section~4 closes the path for planning. Omitting its store gives precisely the four writes in the introduction. In the last row, no virtual return is available. Exchanging \texttt{AB} and \texttt{CD} in \texttt{ABCD} requires preserving one value while rotating each of the two cycles.
\subsection{Whole-record staging and a checkable lower bound}
\label{sec:bound}
We compare against a restricted scheduling model. Choose a set $F$ of whole source records, save all of them simultaneously before any managed write, then issue one overlap-safe copy per record, using the saved source whenever available. The input cannot be split. No other persistent payload storage, reconstruction or redirection is permitted. The schedule must work for arbitrary initial contents. Scratch capacity and cumulative scratch writes both equal $Q(F)=\sum_{i\in F}\ell_i$.

\paragraph{Feasibility.}
Saving $i$ removes its outgoing precedence constraints. Incoming edges from unsaved records remain because writing $D_i$ may destroy their sources. A schedule exists exactly when $F$ intersects every directed cycle of the record graph. Indeed, a cycle of unsaved records admits no valid first write. Conversely, after deleting the outgoing edges of the saved records, every remaining cycle would consist entirely of unsaved vertices. A topological ordering therefore gives a valid schedule whenever $F$ meets all cycles. Its transfer count is $C=r+|F|$. It has $A_D=1$ and $A=1+Q(F)/V$ for $V>0$.

\paragraph{Lower-bound certificate.}
A certificate is a list of cycles and weights proving that every feasible choice of saved records costs at least a stated amount. The construction is a fractional cycle packing.
Assign a nonnegative weight $y_C$ to each of a collection of directed simple cycles $C$. Require that $\sum_{C\ni i}y_C\le\ell_i$ for every record $i$. Then every feasible set satisfies
\[
 Q(F)\ \ge\ \sum_{i\in F}\sum_{C\ni i}y_C
       \ =\ \sum_C |C\cap F|\,y_C
       \ \ge\ \sum_C y_C .
\]
Cycles may share vertices. To construct a certificate, initialize residual capacities to the lengths. Find a cycle on positive-capacity vertices by depth-first search, charge its smallest residual capacity and subtract that amount at each vertex of the cycle. At least one vertex is exhausted per step. A verifier only needs the cycle lists, their weights and the input intervals. The resulting sum is a lower bound, even if the search stops early. The bound applies solely to the specified simultaneous whole-record model. In particular it does not apply to the split schedule in the introduction or to an allocator that reuses scratch over time.

\paragraph{Two feasible schedules.}
A strongly connected component (SCC) is a maximal set of vertices that can all reach one another by directed paths. SCC-all saves every record in each SCC of size at least two. SCC-min selects the shortest source in each such component, breaking ties by original input index. It removes the selected outgoing edges and recomputes components until the graph is acyclic. The name refers to the choice within one component. Global optimality is not assumed. With $E$ record edges and $t$ rounds, the respective time bounds are $O(R\log(1+R))$ and $O(R\log(1+R)+t(R+E))$. Both need $O(R)$ working words when graph storage is reused. Certificate generation is a separate diagnostic.
\section{The compressed relocation planner}

\subsection{Completing the mapping}

We call the list of source intervals the source row and the list of destination intervals the destination row. We validate both rows before omitting identities, whose ranges are disjoint from all other requests.

\paragraph{Normalizing the input.}
Sort the remaining records by source address. Merge $(s,d,u)$ and $(s+u,d+u,v)$ into $(s,d,u+v)$, extending the last output record until either adjacency fails. For an offset $u+x$ in the second part, the combined record sends $s+u+x$ to $d+u+x$, exactly as before. Thus every requested pair and both address sets are unchanged. This scan takes linear time after sorting and produces the maximal runs of each translation. An empty result needs no instructions. Write $R$ for the submitted count and $L$ for the maximum normalized length. If the original maximum is $L_0$, then $L\le R L_0$.

\paragraph{Closing open paths.}
The remaining input defines an injective map $f:S\to D$ by translation, where $S=\bigcup_i S_i$ and $D=\bigcup_i D_i$ now range over the remaining records. If $S=D$, it is already a permutation. Otherwise, match the intervals of $D\setminus S$ and $S\setminus D$ in increasing address order, splitting them as necessary to pair equal lengths. Add these pairs as \emph{virtual} moves, directed from $D\setminus S$ to $S\setminus D$. The two differences have equal total length, since $|S|=|D|$. The completed mapping is therefore a permutation of $U=S\cup D$. Virtual edges are used for the mathematical reduction; they do not correspond to required data writes. Section~\ref{sec:compile} specifies which stores to skip.

Sorting endpoints and sweeping the two families identifies the differences, retaining normalized boundaries. There are $O(R)$ difference ranges, and matching them introduces $O(R)$ virtual moves. Let $M=O(R)$ be the number of completed moves. No virtual move is longer than $L$. The construction uses $O(R\log(1+R))$ time and $O(R)$ metadata. For example, a chain of real moves from $S\setminus D$ to $D\setminus S$ becomes part of a cycle by adding a virtual return edge. Skipping the virtual store ensures that its original starting location remains unchanged.

\subsection{Two-row interval representation}

Give each completed move a unique identifier, called its label. Order the $M$ labels independently by the starting addresses of their source and destination ranges. Conceptually remove gaps from $U$ to obtain a packed axis $[0,N)$, where $N=|U|$, preserving its order. This is only a change of coordinates used in the planner; it entails no actual data movement. The source row and destination row are two partitions of the same axis into intervals, containing each label once and assigning it the same length in both rows. A label describes a translation from its top interval to its bottom interval. The resulting discrete interval exchange is a convenient representation of the completed permutation.

Reduction repeatedly shortens the packed axis at its right end. The remaining segment $[0,n)$ is the \emph{active prefix}. Both rows partition it. To obtain a first-return path, follow the completed permutation from an active position until the first subsequent visit to any active position. Each active label carries a path node representing the first return from its current source interval to its current destination interval in the original permutation. The path may pass through addresses removed in earlier steps. Its argument $x$ is the offset within the current interval. The invariant is that the interior vertices of different first-return paths are disjoint, and also disjoint from the active prefix and from cycles already emitted. The reduction only truncates or subdivides the original intervals of either row, so an emitted seed interval is contained within a normalized source interval and maps back to consecutive physical addresses.

\subsection{Maintaining path records during reduction}
We use the node types defined in Section~\ref{sec:representation}. Initially each label points to a leaf. When a reduction rule combines paths, it appends a node referencing earlier indices and updates the surviving label's root. Earlier nodes remain available to other roots. When a path closes, its root moves into the cycle-group list. The label orderings, lengths and current roots can change without modifying any path node.

\paragraph{Can we merge again during reduction?}
Consider $0\to1$, $1\to3$, $2\to0$, $3\to2$. Removing vertex 3 leaves paths $0\to1$ and $1\to3\to2$ with consecutive starts and consecutive ends. Combining only their endpoints would lose the write to 3. A sufficient test for a single wider path is equal edge counts, matching real or virtual status at each step and physically adjacent ranges in the same order at every vertex. Checking endpoints alone is insufficient. We retain the distinct path records.
 
Each active path and its width form a band of translations. Each path node stores its total edge count and virtual edge count. Their difference counts real edges after identity removal. Concatenation adds these counts and repetition multiplies them by the number of occurrences. The first source and last destination are available directly, even when intermediate vertices have left the active prefix.

\subsection{Elementary reduction}
\label{sec:elementary}

Write $p_i$ for the current path of label $i$. The elementary rule examines the rightmost source label $a$ and the rightmost destination label $b$, with current lengths $\alpha$ and $\beta$, respectively. Each of the following cases removes a suffix of the active interval:

\begin{enumerate}
\item \textbf{Identical labels ($a=b$).} Both intervals occupy exactly the same suffix. For every offset in this suffix the first-return path closes a cycle in the original permutation. Emit a group with that width and path, using the first source of its path as the physical seed. Remove both occurrences of the label.
\item \textbf{Equal lengths ($a\ne b$, $\alpha=\beta$).} Every vertex of the suffix is reached through $b$ and leaves through $a$. Replace the path of $b$ by $\cat(p_b,p_a)$, delete the last source occurrence of $a$ and last destination occurrence of $b$, and replace $a$ by $b$ in the destination row. The remaining label $b$ has the same length as before.
\item \textbf{Longer source suffix ($\alpha>\beta$).} Remove the suffix of length $\beta$. For the label $b$, append a path through the removed tail of $a$:
\begin{equation*}
  p_b\gets\cat(p_b,\rep(p_a,\alpha-\beta,0,1)).
\end{equation*}
Shorten $a$ to length $\alpha-\beta$, and move the last destination label $b$ to immediately after $a$ in that row.
\item \textbf{Longer destination suffix ($\alpha<\beta$).} Symmetrically, prepend the removed tail of $b$ to the path of $a$:
\begin{equation*}
 p_a\gets\cat(\rep(p_b,\beta-\alpha,0,1),p_a).
\end{equation*}
Shorten $b$ to length $\beta-\alpha$ and move the last source label $a$ to immediately after $b$ in the source row.
\end{enumerate}

For example, consider exchanging two adjacent blocks $A$ and $B$ of lengths 5 and 2. Initially the source row is $(A_5,B_2)$ and the destination row is $(B_2,A_5)$. The destination suffix wins: its last two units are composed with $B$, $A$ is shortened to length 3, and the source order is still $(A_3,B_2)$ after the splice. Another step shortens $A$ to length 1. After subsequent contractions the remaining interval emits a single cycle of length 7. The plan records compositions of whole intervals throughout this reduction, rather than seven independently constructed address moves. Equal-sized blocks instead emit a group of cycles whose width is the block length.

\subsection{Acceleration of repeated contractions}
\label{sec:acceleration}

Directly performing the strict-length rules can require a number of contractions proportional to $L$ even for two input intervals. A contraction is one of the two unequal-length cases above. It is strict because one label is longer. We use the batching principle of I and K\"oppl \cite[Lemma~19]{ik}, retaining explicit executable path slices. Consider a maximal phase in which the same label $w$ remains the longer label (the winner) in the same row. Write $W_0$ for its current length. In the opposite row, let $c_1,\ldots,c_k$ be the labels after $w$, visited from right to left, with lengths $b_1,\ldots,b_k$. A complete pass of strict-length contractions relocates these labels back to their original relative order in that row, and decreases the winner's length by $B=\sum_{j=1}^k b_j$. When $B<W_0$, it is possible to perform
\begin{equation}
  q=\left\lfloor\frac{W_0-1}{B}\right\rfloor
\end{equation}
complete passes without eliminating the winner. Let $u_j=\sum_{i=1}^j b_i$. For a source-row winner, append a single repetition node to each loser's path:
\begin{equation}
 p_{c_j}\gets \cat\bigl(p_{c_j},\rep(p_w,W_0-u_j,-B,q)\bigr).
\end{equation}
For a destination-row winner, prepend the slices in reverse order:
\begin{equation}
 p_{c_j}\gets \cat\bigl(\rep(p_w,W_0-u_j-(q-1)B,B,q),p_{c_j}\bigr).
\end{equation}
These expressions represent exactly the paths that would have been constructed by the $q$ successive passes; the winner's path itself has not changed. Shorten the winner by $qB$. At most one incomplete pass remains before the winner changes or an equality case occurs. If the cumulative length of the scanned labels already reaches $W_0$ before the entire suffix has been scanned, no full pass is possible: perform only the applicable elementary steps.

This is an accelerated interval-exchange induction with an explicit symbolic record of which slices of the winner path are concatenated. In contrast to a literal expansion of the contractions, a batch of a million identical-order passes creates only a constant number of nodes per loser. Both orders are doubly linked lists. Each path carries its original addresses.

\subsection{One reduction stage}
Figure~\ref{fig:algorithm} combines the preceding rules. At every step
the active length $n$ equals the sum of the widths in either row.
The input $\mathcal M$ contains the real nonidentity moves. The completed list $L'$ also includes virtual moves. The outputs are the array of path nodes $\mathcal P$, a list $G$ of completed cycle groups and a list $\mathcal U$ of paths left open. The basic algorithm takes $H=0$ and reduces both rows completely.
A positive stopping threshold $H$ leaves the remaining paths open
for the variants of Section~\ref{sec:variants}. During a strict phase
the threshold limits the number of whole passes as described there.
The stopping threshold $H$ is independent of the winner width $W_0$.

\begin{figure}[htbp]
\centering
\begin{minipage}{.96\linewidth}
\hrule\medskip
\textbf{PlanRelocation}$(\mathcal M,H)$\par
\smallskip\small
\begin{tabbing}
\hspace{1.9em}\=\hspace{1.6em}\=\hspace{1.6em}\=\kill
1.\>$L'\gets\textsc{CompleteMapping}(\mathcal M)$\\
\>Order the labels of $L'$ by source and by destination.\\[2pt]
2.\>Associate each label $i$ with a leaf $p_i$ and width $w_i$.\\
\>$n\gets\sum_i w_i$, \quad $G\gets[\,]$\\[2pt]
3.\>\textbf{while} $n>H$ \textbf{do}\\
\>\>$a\gets$ last source label, \quad $b\gets$ last destination label\\
3a.\>\>\textbf{if} $a=b$ \textbf{then} \textsc{EmitCycle}$(a,G)$\\
3b.\>\>\textbf{else if} $w_a=w_b$ \textbf{then} \textsc{Merge}$(a,b)$\\
3c.\>\>\textbf{else} \textsc{ContractPhase}$(w_a>w_b,H)$\\[2pt]
4.\>$\mathcal U\gets$ surviving pairs $(p_i,w_i)$ in reverse source order\\
\>\textbf{return} the path DAG, the ordered cycle groups $G$ and the open roots $\mathcal U$
\end{tabbing}
\hrule
\end{minipage}
\caption{Reduction of a validated list of nonidentity moves. Steps 3a--3c update the rows and $n$ without reading payload values. The first argument of \textsc{ContractPhase} is true when the source row wins.}
\label{fig:algorithm}
\end{figure}

\paragraph{Tracing the $5+2$ exchange.}
Take $\mathcal M=[(0,2,5),(5,0,2)]$. Name the two moves $A$ and $B$. A subscript on a label gives its current width. The destination wins the first phase.
Its width drops from 5 to 1 in two complete passes of length 2.
The source then wins one pass of length 1. Denote the initial leaves by
$p_0,p_1$. Each strict phase adds a repetition and a concatenation, giving
the successive roots $p_3$ and $p_5$.
\begin{center}
\small
\begin{tabular}{@{}lclll@{}}
\toprule
Last operation & $n$ & Source & Destination & Active roots\\
\midrule
2 \ Initialize & 7 & $A_5,B_2$ & $B_2,A_5$ & $A:p_0,\ B:p_1$\\
3c \ Destination wins & 3 & $A_1,B_2$ & $B_2,A_1$ & $A:p_0,\ B:p_3$\\
3c \ Source wins & 2 & $A_1,B_1$ & $B_1,A_1$ & $A:p_5,\ B:p_3$\\
3b \ Merge $(B,A)$ & 1 & $A_1$ & $A_1$ & $A:p_6$\\
3a \ Emit cycle $(A)$ & 0 & $\varnothing$ & $\varnothing$ & none\\
\bottomrule
\end{tabular}
\end{center}
With $H=2$, Step~4 returns $p_3$ then $p_5$ at $n=2$.
They describe $1\to3\to5\to0$ and $0\to2\to4\to6\to1$.
With $H=0$, the last two rows also run. The merge joins $p_5$ to $p_3$
and the emitted group contains one seven-edge cycle.
\subsection{Compiling paths into an executable plan}
\label{sec:compile}
The result of Figure~\ref{fig:algorithm} describes where values must go.
Compilation turns that description into the order in which the executor can
safely overwrite locations. For complete reduction there are only closed
groups. The following rules compile all of them without inspecting the
payload. Section~6 handles the additional open roots of a stopped reduction.

\paragraph{Pointers passed to a block.}
Write $a(D,T)$ for execution of instruction block $a$ with two byte
pointers. At entry, $D$ points to the beginning of the managed array and
$T$ to the beginning of the executor's scratch buffer. Inside a loop, $D$
is the current base for managed offsets. The block $a$ is fixed. A new
invocation can receive a different $D$ and thereby operate on different
bytes. The caller retains its own pointer values. The program stores
offsets, so the same plan can be run on another array.

\paragraph{Copy.}
The arguments of $\texttt{MEMMOVE}(p_d,p_s,w)$ are a destination pointer,
a source pointer and a length in bytes. For every $0\le i<w$, the byte at
$p_d+i$ receives the value at $p_s+i$ immediately before this instruction
began. This defines the result even when the two ranges overlap.
For example, the three calls below use offsets $s,d$ in managed data
and offset $u$ in scratch.
\begin{center}
\small
\begin{tabular}{@{}lll@{}}
\toprule
Call & Read interval & Written interval\\
\midrule
$\texttt{MEMMOVE}(D+d,D+s,w)$ & $[D+s,D+s+w)$ & $[D+d,D+d+w)$\\
$\texttt{MEMMOVE}(T+u,D+s,w)$ & $[D+s,D+s+w)$ & $[T+u,T+u+w)$\\
$\texttt{MEMMOVE}(D+d,T+u,w)$ & $[T+u,T+u+w)$ & $[D+d,D+d+w)$\\
\bottomrule
\end{tabular}
\end{center}
A private save uses the address of the executor's private word in place
of $T+u$. The private word also stays at a fixed address. A program
that uses no external scratch never dereferences $T$.

\par\smallskip\noindent\begin{minipage}{\linewidth}
\textbf{Sequence and repetition.}
Both operations take the incoming pointers explicitly. The child
arguments $a$ and $b$ name instruction blocks. Their calls below are
ordered, so each sees the writes of the preceding calls.
\begin{verbatim}
    SEQUENCE(D, T, a, b)
        a(D, T)
        b(D, T)

    REPEAT(D, T, a, count, base, stride)
        for j = 0, ..., count - 1
            Dj = D + base + j * stride
            a(Dj, T)
\end{verbatim}
\end{minipage}\par\smallskip\noindent
Thus a copy from $D+s$ to $T+u$ in $a$ reads from
$D+\mathit{base}+j\cdot\mathit{stride}+s$ and writes to the same $T+u$
on every iteration. A nested loop adds its displacement to the base it
receives. A negative stride visits successively lower addresses.
Iteration order is significant unless independence has been proved.

A block can also take a copy width. When a repeat binds width $w$,
the body call is $a(D_j,T,w)$. A sequence passes the binding to both
children. A move with an omitted length uses the inherited width.
Each entry starts without a width binding, so a width must be supplied
before such a move executes. We suppress this parameter for fixed widths.

\paragraph{Reversing a path.}
Let $\mathcal R(p)$ be the block that visits the real edges of path $p$
in reverse order. For a real leaf with byte offsets $s,d$ and current
width $w$, the block executes $\texttt{MEMMOVE}(D+d,D+s,w)$.
A virtual leaf emits no instruction. For concatenation and repetition,
the calls made by the compiled block are
\begin{align*}
\mathcal R(\cat(p,q))(D,T)
  &=\texttt{SEQUENCE}(D,T,\mathcal R(q),\mathcal R(p)),\\
\mathcal R(\rep(p,o,t,c))(D,T)
  &=\texttt{REPEAT}(D,T,\mathcal R(p),c,o+(c-1)t,-t).
\end{align*}
Here $o$ and $t$ have been converted to bytes by multiplying by $g$.
The first body call receives $D+o+(c-1)t$ and the last receives $D+o$.
In both calls the scratch pointer is $T$.
A complete child can be shared wherever it appears.
Number edges from zero in dependency order. A cut is a boundary at which we split that sequence for separate traversal. For a prefix or suffix, descend only into the child containing the cut,
reuse complete siblings and represent complete repetitions by a loop.
Write $\mathcal R(p;i,j)$ for the result on edge ranks $[i,j)$.

\paragraph{Closing a cycle.}
Consider one lane with edges $v_i\to v_{i+1}$ for $0\le i<m$ and
$v_m=v_0$. If every edge is real, save $v_0$ in a private temporary,
emit $\mathcal R(p;1,m)$, then restore the saved value to $v_1$.
If edge $j$ is virtual, omit it and emit
$\mathcal R(p;0,j)$ followed by $\mathcal R(p;j+1,m)$.
This starts immediately before the cut and walks backward around the
cycle. Every other virtual edge is skipped as well. No temporary payload
is required in this case. A loop over lane offsets covers the group.
Concatenating the group programs gives the executable plan $\Pi$.

\paragraph{Recovering the opening example.}
Completion adds the virtual edge $4\to2$ to the path in Section~1.
Starting the description at 0 gives
$0\to3\to1\to4\to2\to0$.
The cut has rank 3. Let $D$ point to the initial \texttt{A}. The first window emits
$4\gets1$, $1\gets3$, $3\gets0$, and the second emits $0\gets2$.
The first move is $\texttt{MEMMOVE}(D+4,D+1,1)$. The four moves form exactly $\Pi$ from the introduction.
Compilation ends here. Only execution changes \texttt{ABCDE} to \texttt{CDCAB}.

\section{Guarantees of the basic algorithm}

\subsection{Preservation of the relocation mapping}

\begin{lemma}
Each elementary reduction preserves the first-return invariant on the remaining active prefix and emits only complete, disjoint cycles of the original completed permutation.
\end{lemma}
\begin{proof}
Initially the invariant holds because every path is an original translation and its interior is empty. For distinct rightmost labels with equal lengths, a removed suffix vertex has its predecessor under the induced map in the source interval of $b$, and its successor in the destination interval of $a$. Both are outside the suffix. The new first-return path is thus the path of $b$ followed by the path of $a$. The equal-length merge records exactly this composition.

If the source suffix is longer, the removed suffix consists of the final $\beta$ vertices of the source interval of $a$ and all vertices of the destination interval of $b$. Each removed vertex likewise has its induced predecessor and successor outside that suffix. Composing the appropriate slice of $a$ after $b$ replaces the two paths through the removed vertex by one path. The destination splice expresses the image order of the shortened winner and the extended path. The opposite strict-length case is symmetric. Since the induced map is bijective, each removed vertex is encountered by exactly one such composition, preserving the disjointness of path interiors.

If the last labels agree, their source and destination intervals coincide. Each first-return path closes at its own starting point, and the paths for distinct offsets have disjoint interiors. They are complete cycles and can be emitted independently of the remaining mapping.

As long as the active domain is nonempty, both rows have a rightmost
label. Each label also occurs in the opposite row, so the splice points
exist. Equal labels permit emission. For distinct labels, comparing
their widths selects a merge or one of the two strict contractions.
Each operation decreases the sum of the active widths in either row
by a positive integer. Thus complete reduction cannot get stuck or
continue indefinitely. It ends with both rows empty, at which point
the emitted cycles partition $U$.
\end{proof}

The accelerated rule is a compressed execution of elementary steps: after a full pass the opposite row is restored, the winner loses exactly $B$ units, and its referenced path remains unchanged. The repetition offsets are the elementary offsets in their original composition order. Thus acceleration preserves the lemma, irrespective of the number of passes represented by a node.

\subsection{Executing the plan and attaining unit amplification}

We execute the program of Section~\ref{sec:compile} with private temporaries.
A group represents independent cycles, one per lane. Within a cycle a
virtual edge supplies a cut. If no such edge exists, saving the first
source supplies the cut instead. Both cases leave a sequence of real
edges that can be executed in reverse dependency order.

\begin{theorem}[Logical write volume]\label{thm:logical-writes}
Execution of the returned plan produces the specified relocation, leaves every other address in the managed data unchanged, and uses at most two private transfer-unit values per simultaneously executed cycle. With these values held in uncharged private temporaries, it achieves $W_D=V$ and $W_T=0$, hence $A_D=A=1$ for $V>0$.
\end{theorem}
\begin{proof}
By the preceding lemma the completed cycles partition the domain.
In a real cycle, saving $v_0$ protects the only value that would otherwise
be lost when $v_{m-1}$ is copied to $v_0$. Each successive reverse move
reads its source before the preceding edge overwrites that location.
The final restore supplies the original value of $v_0$ to $v_1$.
A virtual cut starts the same traversal at a destination whose old
value is unneeded. Skipping any other virtual edge splits the traversal
into independent open paths. The composition rules in
Section~\ref{sec:compile} preserve this order by induction on the path DAG.
Only real edges store, so every moved destination is written once
and every other location remains unchanged. A saved value and the value
in flight suffice. No external scratch is written. For any moved destination one can choose initial
values that differ at that destination and its source. A schedule determined
only by the layout must therefore write that destination. Summing over
the moved destinations gives the matching lower bound.\end{proof}

The scratch bound is for payload values, not for metadata or the traversal stack. The theorem does not require materializing even a very long cycle or maintaining a visited array indexed by the data volume.

\subsection{Output-sensitive planning bound}

Sorting and completion take $O(R\log(1+R))$ time. The two active rows are maintained as doubly linked lists with constant-time splices; each elementary contraction or merge creates a constant number of nodes and uses constant metadata time. For a strict phase, scanning the opposite suffix takes time proportional to the number of scanned labels. If a batch is possible, each scanned label generates a constant number of DAG nodes. Otherwise, every scanned label except at most the final one participates in an elementary contraction. Each complete or partial pass therefore costs time proportional to the number of nodes it creates, with constant overhead per phase. A cycle group's physical seed is the stored first source of its root and is available in constant time. At most $M$ groups are emitted, since each group removes a label. Hence the total word-RAM planning time and metadata space satisfy
\begin{equation}
  t_{\rm plan}=O(R\log(1+R)+P),\qquad S=O(R+P).
\end{equation}
In the word random-access machine (word RAM) model, a word is assumed large enough to hold input addresses, interval lengths, repetition counts, and node references, and the indicated arithmetic on those words takes constant time. This is an output-sensitive bound in the size of the \emph{compressed} plan, not the number of data elements moved or the length of an expanded path.

\subsection{Worst-case size of the compressed plan}

The following derivation adapts the phase-count argument of I and K\"oppl \cite[Lemma~20]{ik} to multiple cycle-group emissions and a maximum initial interval length. It bounds the number of records in our executable DAG.

\begin{theorem}
For $R$ submitted records with maximum normalized length $L$ in transfer units, the compressed plan has size
\begin{equation}
 P=O\bigl(R^2\log(1+L)\bigr).
\end{equation}
\end{theorem}
\begin{proof}
Let a strict phase start with winner length $\ell_j^{\rm in}$ and end with its positive residual $\ell_j^{\rm out}$. Define $\delta_j=\log_2(\ell_j^{\rm in}/\ell_j^{\rm out})$. At the end of a maximal strict phase, the shortened winner is still
rightmost in its row. The newly exposed label in the opposite row has
at least the residual width, since otherwise the phase would continue.
Equality leads to a merge or emission. Thus, for two consecutive strict
phases with no intervening merge or emission, the winner changes rows
and the previous winner becomes the first loser. Its entire residual
width is removed from the new winner, so $\ell_{j+1}^{\rm out}\le \ell_{j+1}^{\rm in}-\ell_j^{\rm out}$. It follows that $\ell_j^{\rm out}+\ell_{j+1}^{\rm out}\le \ell_{j+1}^{\rm in}$ and $\ell_j^{\rm out}\ell_{j+1}^{\rm out}\le (\ell_{j+1}^{\rm in})^2/4$. Equivalently,
\begin{equation}
 \delta_j+\delta_{j+1}+\log_2\frac{\ell_{j+1}^{\rm in}}{\ell_j^{\rm in}}
 =\log_2\frac{(\ell_{j+1}^{\rm in})^2}{\ell_j^{\rm out}\ell_{j+1}^{\rm out}}\ge 2.
\end{equation}
Summing over such adjacent phases telescopes the third term. In a maximal chain of $m$ phases it gives $2(m-1)\le 2\sum_j\delta_j+\log_2 L$, because every active length lies between 1 and $L$. The potential $\Phi=\sum_i\log_2\ell_i$ over active labels decreases by exactly $\delta_j$ during a strict phase and never increases at a merge or a group emission. Consequently the sum of all $\delta_j$ is at most $M\log_2 L$. Each merge or emission removes a label, so at most $M+1$ chains occur. The total number of strict phases is therefore $O(M\log(1+L))$.

By acceleration, any strict phase creates $O(M)$ nodes: at most one batch operation per loser and one incomplete pass over the suffix. Merges and group emissions together use $O(M)$ further nodes or descriptors, and there are initially $M$ leaves. Thus $P=O(M^2\log(1+L))$. Completion establishes $M=O(R)$ without increasing the maximum range length above $L$, giving the stated bound.
\end{proof}

The logarithmic dependence on the largest range length is important. For example, if two blocks have lengths $L$ and 1, elementary contraction can require $\Theta(L)$ steps, whereas one repetition node can represent the repeated compositions. Neither the plan size nor its construction time is guaranteed to be linear in the number of input records alone; the bound reflects the possibility of many changes of the winning label. It also does not bound the number of device copy commands or the execution time by the same expression.

\subsection{Uniform scaling after input normalization}
Scaling by a positive integer preserves both adjacency tests and source order. Normalization therefore commutes with scaling.
\label{sec:scaling}

The worst-case logarithmic term allows relative interval sizes and overlap relationships to vary as the input grows. Uniform scaling is a special case that provides a consistency property of the representation: it is equivalent to refining the transfer granularity of a normalized geometry, and a direct baseline may undo this scaling by choosing a coarser common unit.

\begin{lemma}[Uniform scaling]\label{lem:scale}
Consider complete reduction with the same ordering and tie-breaking
rules in both runs. For a positive integer $k$, replace each input move $(s_i,d_i,\ell_i)$ by $(ks_i,kd_i,k\ell_i)$, keeping the transfer-unit size fixed. The planner emits the same number of leaves, concatenation and repetition nodes, and cycle-group descriptors, with identical DAG topology, repetition counts and edge-count annotations. All group seeds, widths, repetition offsets and strides are multiplied by $k$. In particular, $P$, the DAG depth and the number of reduction phases are unchanged, while $V$ grows by a factor of $k$.
\end{lemma}
\begin{proof}
Scaling by a positive integer preserves interval order, intersections, differences and equalities. The sweep that constructs virtual moves consequently introduces the same records with endpoints and lengths scaled by $k$. The two packed rows have identical label order. In each elementary reduction the tests of equality and relative length give the same outcomes, and the shortened lengths and slice offsets are scaled. The accelerated rule also has the same control sequence: for positive integral $W_0$ and $B$, $\lfloor(kW_0-1)/(kB)\rfloor=\lceil W_0/B\rceil-1=\lfloor(W_0-1)/B\rfloor$. Thus every full pass has the same repetition count, and every partial pass performs the same contractions. All path compositions create identical node types and child references; the translation offsets and strides in their repetition nodes scale by $k$, while their edge, real-write and virtual-edge counts do not change. For an emitted group, both the packed seed coordinate and its physical-coordinate conversion scale by $k$, as does its width. Induction over the construction proves the claim. Since all nonidentity input lengths scale and their identity status is preserved, the moved volume is multiplied by $k$.
\end{proof}

This property is expressed in fixed-size word records and constant-time word operations, assuming sufficient address and counter width, as in the preceding analysis. It does not require the expanded graph to be materialized even as the buffer volume grows. For early termination, scaling the capacity and stopping thresholds by the same factor also preserves every stopping decision.

\subsection{DAG depth and access by rank}
\label{sec:rank}

\begin{theorem}[Depth and rank access]
The depth $h$ (maximum number of nodes on a root-to-leaf path) of the path DAG constructed by the planner satisfies $h=O(R\log(1+L))$. An edge at any given rank of a path can be located in $O(h)$ time and $O(1)$ auxiliary words, without enumerating earlier edges. A contiguous subpath of $s$ edges can be traversed lazily in
$O(1+sh)$ time with an $O(h)$-word stack.
\end{theorem}
\begin{proof}
During a strict phase the winner's path is unchanged. Each loser path is updated at most once by the batched pass and once by the incomplete pass, and each update adds at most two levels (a repetition and a concatenation). Thus the maximum DAG depth increases by at most four in a phase. Each equal-length merge adds at most one level; group emission adds none. The phase bound above and the $O(M)$ merges yield the claimed depth, including historical nodes retained in the DAG.

Let $e(p)$ denote the annotated number of leaf edges of node $p$. For a zero-based rank $r<e(p)$ and offset $x$, a concatenation node chooses its first child if $r<e(p_1)$, or its second child with rank $r-e(p_1)$ otherwise. For a repetition node with child $p_1$, define $j=\lfloor r/e(p_1)\rfloor$, replace $r$ by $r\bmod e(p_1)$ and $x$ by $x+o+jt$, and descend to $p_1$. At a leaf these values identify the original edge. Each step follows one child and requires a constant number of words and arithmetic operations. There are at most $h$ such steps.

For a rank interval, each stack frame stores a node reference, an offset,
a starting rank and a remaining length. Descend to the child containing
the first requested edge, processing the part of the interval that fits
in that child. Keep at most one continuation for the rest. At a repetition
node the quotient and remainder above locate the first intersecting
copy directly. The continuation records the next rank, so the stack
holds at most one frame per level, or $O(h)$ words.

For a frame $i$ with $n_i$ remaining edges and node height $h_i$, assign
potential $n_i h_i$. The initial potential $\Psi=\sum_i n_i h_i$ is at most $sh$.
A descent transfers $m\geq 1$ edges to a child of height at most $h_i-1$.
Any continuation retains only $n_i-m$ edges at height $h_i$, so $\Psi$
decreases by at least $m$. Emitting a leaf removes one unit of potential.
Each step takes constant time and decreases $\Psi$. There are at most
$sh$ steps, and an empty interval needs only the initial test.
\end{proof}

Rank access is particularly useful when a single cycle has a small compressed plan but an expanded length of millions of edges. The original permutation need not be traversed even once to locate a cut point. The next result gives a tighter aggregate bound when the executor traverses all cycles.

\subsection{Linear time for a complete execution}
\label{sec:linear-execution}

Locating each successive edge by a separate rank query would charge
the depth of the DAG repeatedly. Cycle can instead keep a traversal
stack and resume where the previous move left off.

\begin{lemma}[Sequential execution of Cycle]
\label{lem:linear-execution}
Given the completed Cycle plan of Section~\ref{sec:compile}, a sequential
executor takes $\Theta(V)$ time for $V>0$, including plan traversal,
address computation and data movement. It uses $O(h)$ stack words.
We use the word RAM model above with a fixed transfer-unit size and
constant time per unit read or written. An empty plan takes $O(1)$ time.
\end{lemma}

\begin{proof}
For counting only, unfold the path DAG into one ordered tree per
cycle lane, before cutting the cycle or omitting virtual edges.
Each use of a shared node is a separate occurrence. A concatenation
has two children and a repetition of count $k$ has $k$ children,
one per iteration. The completed cycles partition $S\cup D$ after
identity removal. Thus the forest has exactly
\[
  N=V+|D\setminus S|\le 2V
\]
leaves: one per real or virtual unit edge.

If the forest has $c$ roots, summing the number of children minus one
over internal nodes gives $N-c$. Hence at most $N-c$ nodes have two or
more children. A repetition of count one needs separate attention.
In both the elementary and accelerated rules, each such slice is
introduced as a child of a new concatenation whose other child is an
existing path root. Path roots are leaves or concatenations. Thus
each unary occurrence has a distinct concatenation parent, even after
unfolding shared paths. The forest has at most $3N-2c$ nodes in all.

A depth-first walk uses constant work per node and per parent-child
transition. A loop updates its offset once per iteration. The executor
never materializes the forest. For a cycle with $m$ edges, the two
reverse ranges on either side of a virtual cut each visit at most
the full tree for that lane. A real cycle needs just one such range
and a constant-time save and restore. Even finding the cut by descending
the annotated tree once costs $O(m)$, by the same count for that tree.
Compiling the ranges in advance retains complete subtrees and trims
the boundary branches, so the same bound covers replay of the basic
compiled blocks. Lane and group iteration costs $O(c)$ in total.
The stack holds only a constant number of words per level.

Summing over lanes gives $O(N)=O(V)$ work. The $V$ managed writes
of Theorem~\ref{thm:logical-writes} give the matching lower bound.
\end{proof}

The bound starts after planning and compilation. It concerns sequential
work for Cycle and makes no prediction about elapsed GPU time.

\section{Two execution variants with bounded scratch}
\label{sec:variants}
\paragraph{Why spend more writes?}
Section~5 proves that the basic schedule minimizes logical writes.
Two schedules can nevertheless move the same volume in linear time
and differ substantially in elapsed time. Consider exchanging two
large, equal intervals. Each pair of corresponding bytes is independent.
The executor can exchange one pair at a time through a private temporary,
or save a contiguous slice, copy the opposite slice and restore the
saved slice. Both methods write each managed byte once. The second also
writes to scratch, but each transfer can now cover many adjacent bytes.

\paragraph{What the memory hierarchy changes.}
On a CPU, accesses to nearby addresses can use several bytes from a
cache line before it is evicted. Following a long dependency path among
distant intervals can instead bring in a line for only a few useful bytes.
A small scratch buffer reused immediately may stay in cache even when
the managed array is much larger. Consequently, an additional logical
write to scratch need not imply an additional write to main memory.

On a graphics processing unit (GPU), adjacent accesses can be combined into fewer global-memory transactions. A slice may fit in on-chip shared memory even when the full array resides in global memory~\cite[Sections~10.2.1 and~10.2.3]{gpuaccess}. Overlapping ranges still require the read-before-write guarantee of a contiguous move.

\paragraph{Two ways to obtain wider moves.}
Call the complete reduction of Sections~4 and~5 \emph{Cycle}.
We now vary when the reduction stops and how long saved values occupy
scratch. \emph{Snapshot} stops when all remaining starts fit and saves
them together. Every moved destination still receives exactly one write.
For closed layouts, \emph{Reuse} stops earlier and releases the scratch
after each path slice. It can expose wider moves and independent work
at the cost of provisional writes to managed data.

The following analysis bounds the writes of both variants and proves
that successive slices can safely reuse one buffer. We charge every
external scratch write in $A$, regardless of where it is served.
The memory hierarchy motivates the schedules but is not an assumption
in their proofs. Section~8 compares logical writes and transfer counts. Section~\ref{sec:gpu} describes a Vulkan implementation of these schedules.

A checkpoint is an active length at which reduction may stop. The ordered list $\mathcal H$ specifies intermediate thresholds. Figure~\ref{fig:stages} separates checkpoint selection from the reduction
of Figure~\ref{fig:algorithm}. With no intermediate thresholds, $K=0$
gives Cycle and $K>0$ gives Snapshot. Reuse supplies one or more
intermediate thresholds greater than $K$. Only the final snapshot
requires the entire surviving domain to fit in the buffer.
Theorems~\ref{thm:snapshot} and~\ref{thm:reuse} count writes for the
basic schedules, which use private temporaries for emitted cycles.
Section~\ref{sec:block} adds the scratch writes for widening emitted
cycles and blocking loops. The ratio $A$ includes all external scratch
writes in either case.
\begin{figure}[htbp]
\centering
\begin{minipage}{.96\linewidth}
\hrule\medskip
\textbf{BuildPlan}$(\mathcal M,K,\mathcal H)$\par
\smallskip\small
\begin{tabbing}
\hspace{1.5em}\=\hspace{1.5em}\=\kill
$\mathcal M\gets\textsc{NormalizeInput}(\mathcal M)$ \quad (validate, omit identities, sort and merge)\\
$\Pi\gets[\,]$\\
\textbf{if} $K=0$ or the layout is partial \textbf{then} $\mathcal H\gets[\,]$\\
\textbf{for} $H$ \textbf{in} $\mathcal H$ followed by $K$ \textbf{do}\\
\>$(\mathcal P,G,\mathcal U)\gets\textsc{PlanRelocation}(\mathcal M,H)$ \quad (Figure~\ref{fig:algorithm})\\
\>Append the compiled cycles of $G$ to $\Pi$ using paths in $\mathcal P$.\\
\>\textbf{if} $H=K$ \textbf{then}\\
\>\>Append the snapshot schedule for $\mathcal U$ to $\Pi$ and \textbf{break}.\\
\>Append the intermediate slice schedule for $\mathcal U$ to $\Pi$.\\
\>$\mathcal M\gets$ nonidentity endpoint translations of $\mathcal U$\\
\>\textbf{if} $\mathcal M=\varnothing$ \textbf{then break}\\
\textbf{return} $\Pi$
\end{tabbing}
\hrule
\end{minipage}
\caption{Planning with capacity $K$ and a decreasing list $\mathcal H$ of thresholds greater than $K$. The two schedules for open paths are defined in the following subsections. All payload operations are deferred until execution.}
\label{fig:stages}
\end{figure}
\subsection{Stopping reduction}
A stage is one call to the reduction procedure together with the schedule compiled from its output. For a threshold $H$, keep the current active length $n$, initially $N$. Stop at the first update boundary with $n\le H$. An update is a merge, an emission, a batch of full passes or a single contraction in an incomplete pass. For an accelerated run of $q$ full passes each removing $b$ units, use
\[
 q'=\min\{q,\lceil(n-H)/b\rceil\}\qquad(n>H).
\]
Test again before the incomplete pass. This rule can leave fewer than $H$ units. It avoids taking further full passes after the target has been reached. Each active label contributes its width and path root. Previously emitted groups remain part of the plan. The additional test costs constant time per update, and recording active labels costs $O(R)$.

Let $X$ be the surviving set in original addresses. For each active label of width $w$, read its edges at offset zero as a sequence of translations
\[
 I_0\longrightarrow I_1\longrightarrow\cdots\longrightarrow I_k,
 \qquad |I_j|=w .
\]
Offsets translate all these intervals together. The $I_0$ intervals partition $X$, as do the $I_k$ intervals, possibly in another order. By Lemma~1, between successive visits to $X$ every point outside $X$ in a cycle meeting $X$ belongs to exactly one such path interior. The other cycles have already been emitted. In particular, endpoints can overlap starting intervals even though the interiors are disjoint.

\subsection{Variant 1. Snapshot for a general input}
Set $H=K$. Copy every starting interval to a separate slice of scratch before writing any part of the active paths. For each path, visit its edges in reverse order. Use the saved source for the first edge and the managed source for every other edge. Skip stores on virtual and identity edges. Execute emitted cycles separately as in Section~5.2.

\begin{theorem}[Single snapshot]\label{thm:snapshot}
For $Q=|X|\le K$, the procedure realizes the relocation with $W_D=V$, $W_T=Q$ and $W=V+Q$. Thus $A=1+Q/V$ and $A_D=1$ for $V>0$.
\end{theorem}
\begin{proof}
Each internal source is read before its predecessor can overwrite it. All starting values are saved, so a write to an endpoint cannot destroy an unread source. The real edges write precisely their prescribed values, and virtual edges leave locations outside the real destinations unchanged. Each nonidentity real edge writes once. Saving the whole active domain adds $Q$ writes, including any unnecessary saves of virtual sources.
\end{proof}

\subsection{Variant 2. Sequential reuse for closed layouts}
Assume $S=D$, omit identity records and take $K>0$. Choose a finite decreasing list of intermediate thresholds greater than $K$. At each threshold reduce the current permutation, execute any emitted cycles, and process the surviving paths as follows. An interval wider than $K$ is processed in corresponding slices of at most $K$ units. The same scratch is reused immediately after a slice finishes.

\begin{quote}
For a path of $k=1$ edge, defer its translation unchanged. For $k\ge2$, perform the following operations on each slice.\\
1. Save the slice of $I_{k-1}$ in scratch.\\
2. For $j=k-1,k-2,\ldots,1$, copy the slice of $I_{j-1}$ to $I_j$.\\
3. Write the saved slice to $I_0$.\\
After all paths finish, retain the translations $I_0\to I_k$. Drop identities and continue on this smaller permutation. At the end use the single snapshot with threshold $K$.
\end{quote}

For example, on the path $a\to b\to c\to d$, save $c$, copy $b$ to $c$ and $a$ to $b$, then put the saved value at $a$. The remaining move $a\to d$ will deliver the original value of $c$. Writing it directly to $d$ could destroy the start of a different path. This is why simply saving one start at a time in the preceding snapshot algorithm would be incorrect.

\begin{theorem}[Reuse and independence]\label{thm:reuse}
At an intermediate stage the slices can execute in any order. The serial algorithm requires at most $K$ external payload units. If $\Sigma_{\rm path}$ is the sum of widths of all intermediate paths with at least two edges, counted again at each stage, and $Q$ is the final snapshot size, then
\[
 E_D\le \Sigma_{\rm path},\qquad W_T=\Sigma_{\rm path}+Q,\qquad W\le V+2\Sigma_{\rm path}+Q.
\]
\end{theorem}
\begin{proof}
The rotation touches only the start and interior of a path slice. These sets are disjoint across all slices. It finalizes the interior and leaves the value owed to the endpoint at the start. For a one-edge path that value is already at the start. The starts and endpoints each partition the same surviving set $X$.
Pairing each start with its endpoint therefore gives a bijection on $X$.
At a fixed point the value is already final, and no other translation
uses that point as a source or destination. Removing all fixed points
leaves a permutation on the remaining positions. Induction over stages and the single-snapshot theorem prove correctness.

Every finalized interior or emitted cycle position leaves the active domain permanently. Counting such final writes and the terminal managed writes costs at most $V$. For each processed intermediate slice, one additional write per unit saves the tail in scratch and one places it at the start. The latter may already be final. Summing gives the bound. Slice widths and the final snapshot are each bounded by $K$, and their storage lifetimes do not overlap.
\end{proof}

Each intermediate slice of width $x$ with at least two edges finalizes at least $x$ interior units. These leave the active domain permanently. Hence $\Sigma_{\rm path}\le V$ and the unblocked Reuse schedule has $W_D\le 2V$, independently of the number of thresholds. The bound $E_D\le \Sigma_{\rm path}$ also gives a sufficient test for a relaxed budget. A planner can use the exact compiled count when the bound is loose.

The residual records are ordinary translations in original coordinates. The source of the first edge and destination of the last edge can be maintained at each node by composition, including the first and last offsets of a repetition. With this annotation, extracting residual records takes constant time per root. The prototype instead uses rank queries. For $d$ intermediate stages there are at most $d+1$ planner calls, each with at most the original number of labels and no greater maximum length. The single-plan bound applies per call. A finite threshold list guarantees termination even if a stage makes no progress.

\paragraph{Execution on a GPU.}
The disjointness proved above gives a unit of parallel work. Lanes in
one workgroup can rotate a slice at consecutive offsets. If the group
saves its own $b$ payload words locally, it needs $b\le K_{\rm wg}$. If $p$
groups instead save disjoint slices in the external buffer at the same
time, those saves require $pb\le K$. A value needed by a different
group must remain accessible to that group. Section~\ref{sec:hybrid}
shows how to place only the cross-group boundaries in external scratch.

Keep the backward order within each path. In particular, splitting an overlapping \texttt{MEMMOVE} across lanes can overwrite unread sources. One safe implementation stages a whole tile before writing it, synchronizes before reusing the tile and processes tiles from high to low addresses for a right shift, or low to high for a left shift. Finish all slices before starting the next stage, for example with a kernel boundary and a memory dependency. A workgroup barrier alone cannot order different groups. In the terminal Snapshot, complete all saves before any managed write and keep the saved data accessible until restoration. These are implementation constraints. Section~\ref{sec:gpu} describes how the Vulkan implementation orders dependent copies.

\paragraph{Merging between stages.}
Once a stage has emitted all its interior moves, only ordinary endpoint translations remain for the next stage. The input scan is then valid again. We tested the three intermediate thresholds of Section~8 on nine closed layouts. Of 25 stage outputs, 24 were nonempty and none admitted a further merge. We therefore normalize only at entry. This observation concerns those inputs and thresholds.

\paragraph{Scope.}
A virtual edge can lead to a location whose original contents must be preserved. The intermediate rotation would temporarily repurpose such storage. For partial layouts we use a single snapshot and restrict the reuse theorem to closed layouts. With zero budget the first-return algorithm always completes the reduction.

\subsection{Executing open paths from their destinations}
\label{sec:wave}
A partial input can sometimes be executed directly by the method used in the introduction. For the real map $f:S\to D$ after removing identities, initialize $F_0=D\setminus S$. The set $F_j$ is the current frontier, the destinations safe to overwrite in this round. We call one round a wave. In wave $j$, copy the original values at $f^{-1}(F_j)$ to $F_j$, then set $F_{j+1}=f^{-1}(F_j)$, taking preimages only for elements of $F_j\cap D$. Stop when no copy remains. Intersecting the current frontier with sorted destinations gives the corresponding source intervals by translation. Merge adjacent copies when their source and destination offsets both advance contiguously.

Every open path has one destination-only endpoint. The waves walk it backward one edge at a time, so its next write only touches a value already consumed or an initially free destination. The final source-only vertex is never overwritten. Distinct paths are disjoint, and no cycle intersects a frontier. Thus coverage of all $V$ real edges certifies the absence of genuine cycles. The number of nonempty waves in that case equals the maximum open path length. The cost can still be excessive on a long path, for instance a shift by one byte.

A planner can try this procedure for a bounded number of frontiers.
Only coverage of every real edge permits replacing the entire stage by
the wave schedule. If the search stops earlier, the first-return
schedule remains valid. The wave recurrence itself needs no DAG.
\paragraph{Why the schedules respect the access bounds.}
Removing identities can only shrink the permitted sets.
Completing a path pairs existing endpoints in $U$, so even a saved
virtual source belongs to $U$. A leaf refers only to these positions.
Concatenation reorders no addresses within its children, and repetition
selects valid slices of the child. Induction on the path representation
therefore confines every visited vertex to $U$, including vertices
removed from the active rows. Cycle and Snapshot issue managed stores
only along real edges, whose targets lie in $D$. Reuse also stores
provisional values, but requires a closed layout, where $U=D$.
Reverse waves read preimages in $S$ and write frontiers in $D$.
These arguments apply to each individual transfer, independently of
the final values.

\section{Widening transfers and counting operations}
\label{sec:program}
Section~\ref{sec:compile} gives the order of moves. Section~6 gives the
values that must survive each stage. We now ask which adjacent moves can
be combined without changing either property. We evaluate graph size,
write volume and transfer count separately. A short
program can execute a long sequence of narrow transfers.

\subsection{A reusable loop body}
\label{sec:body}
Consider an intermediate path $A\to B\to C$ of width 12,288 bytes.
Here $A,B,C$ are byte offsets from the original managed base $D$.
Each interval consists of three slices of width $w=4096$.
The current stage must deliver the original contents of $A$ to $B$
and preserve the original contents of $B$ for a later move to $C$.
It does so by exchanging corresponding slices of $A$ and $B$.
One scratch slice at $T$ suffices.

Define the body once. Its parameter $P$ is the managed base for
\emph{one invocation}. The offsets $A$ and $B$ stay constant.
\par\smallskip\noindent\begin{minipage}{\linewidth}
\begin{verbatim}
    ExchangeSlice(P, T)
        MEMMOVE(T,     P + B, w)
        MEMMOVE(P + B, P + A, w)
        MEMMOVE(P + A, T,     w)

    REPEAT(D, T, ExchangeSlice, count=3, base=0, stride=w)
\end{verbatim}
\end{minipage}\par\smallskip\noindent
The loop calls \texttt{ExchangeSlice} three times. Expanding just the
calls makes the two pointer arguments visible.
\begin{center}
\small
\begin{tabular}{@{}clll@{}}
\toprule
$j$ & Body call & Managed slice starts & Scratch range\\
\midrule
0 & \texttt{ExchangeSlice}$(D,T)$ & $D+A,\ D+B$ & $[T,T+w)$\\
1 & \texttt{ExchangeSlice}$(D+w,T)$ & $D+A+w,\ D+B+w$ & $[T,T+w)$\\
2 & \texttt{ExchangeSlice}$(D+2w,T)$ & $D+A+2w,\ D+B+2w$ & $[T,T+w)$\\
\bottomrule
\end{tabular}
\end{center}
For example, the first instruction of iteration 1 reads
$[D+B+w,D+B+2w)$ into $[T,T+w)$. Iteration 0 has already restored its
saved bytes to $[D+A,D+A+w)$, so overwriting the scratch slice is safe.
Issuing the three saves first would overwrite the first two saved slices before either could be restored.

After the loop, $B$ holds the original contents of $A$ and $A$ holds
the original contents of $B$. The residual move $A\to C$ belongs to the
next stage. The nine calls write $6w$ managed bytes and $3w$ scratch
bytes. The peak scratch requirement is just $w$.

\subsection{Combining contiguous translations}
The reverse traversal
of Section~\ref{sec:compile} sometimes reduces to a single overlapping move.

We call replacing consecutive copies by one equivalent contiguous copy \emph{translation fusion}. Fusion preserves both access bounds because the merged source and
destination ranges are exact unions of the original ranges. Equal
translation offsets alone do not justify copying across a gap.
A complete block can use a width parameter at all its leaves. A prepass classifies each block as unreachable, used at one width, or used at several widths. The compiler can replace a chain of adjacent translations of step $+w$ or $-w$ by one overlapping move when the width is known to be $w$ and every slice fits. Indeed, for positive step the reverse traversal reads the high addresses first, and for negative step it reads the low addresses first. In either case every destination receives the original source bytes, exactly as for a single \texttt{memmove}. A shared block has a fixed width only if it is reachable and all
reachable callers agree on the width. Otherwise the block keeps its width
parameter. A particular call may still qualify for fusion independently.

\subsection{Using scratch for emitted cycle groups}
A group may be complete before the stopping threshold is reached. Such groups run before the stage saves its active starts. For an emitted group with no virtual edges let $u$ be its width in bytes, $b$ the private word size and $k=gK$ the available scratch bytes. If $k>b$ and $\lceil u/k\rceil<\lceil u/b\rceil$, the compiler chooses scratch slices of at most $k$ bytes. Otherwise it uses the private word. The zero-scratch Cycle policy always takes the latter branch. This rule depends on the group's width and applies to any cycle length.

For each slice, save the first source, copy the remaining edges in reverse order, then restore the saved band to the first destination. A shorter final slice uses the same rule. While a saved band is live, the compiler excludes that part of scratch from nested loop blocking. It propagates the same slice widths into shared blocks during its prepass. Every offset belongs to a separate cycle, so grouping consecutive offsets preserves all dependencies. The buffer is free again before the next slice. In Section~\ref{sec:representation}'s exchange the two leaves first merge and then close, so the final snapshot is empty. The entire 4 KiB is available to the emitted group.

\begin{theorem}[Program equivalence and size]
The compiled program realizes the staged relocation in Section~6. For one reduction stage with $P'$ path records and descriptors, depth $h$ and $r$ active or emitted descriptors, the program uses $O(P'+r(1+h))$ records and takes the same order of work to generate after reduction. Explicit reverse-wave lists, if used, add their own length.
\end{theorem}
\begin{proof}
Induction on path height gives the required reverse order by the three compilation rules. Restricting a traversal to a prefix or suffix preserves that order. A fused translation preserves its final contents by the overlap argument above. The surrounding saves and restores retain their order and storage spaces. For an emitted real cycle we equivalently save the first source, execute all later edges in reverse and restore the saved value to the first destination. Grouping independent offsets into slices preserves the same operation on each cycle, whether the save is private or in scratch.

Number nodes with children before parents. A forward pass computes
edge counts and virtual-edge flags. A backward pass combines the width
information from all callers before visiting a shared child. Each pass
does constant work per node and child reference. Memoization creates
at most one generic complete body per node. A specialized translation at a call site costs one instruction. At each level of a cut, at most one child remains partially covered and a constant number of operations represent the rest. Each descriptor has a constant number of cuts and slice classes (full slices and a possible tail). Charging one unit for each node visit and each emitted record gives
$O(P'+r(1+h))$ generation work in the word RAM model. A reference to
a shared body occupies one record regardless of its invocation count.
\end{proof}

\subsection{Blocking a repeated chain}
\label{sec:block}
Loop blocking groups consecutive iterations into a tile and widens corresponding copies within the tile. A loop can be contiguous along the iteration axis even when successive moves in its body alternate between distant addresses. Index the moves by $j$ and the iterations by $i$ starting at zero. With initial address $d_j$ and common signed stride $t$, let $D_j(i)=d_j+it$ denote the address of a width-$w$ range, with $|t|=w$. We recognize a body of $k\ge2$ moves in this order:
\[
 D_0(i)\gets D_1(i),\quad \ldots,\quad
 D_{k-2}(i)\gets D_{k-1}(i),\quad
 D_{k-1}(i)\gets D_0(i+1).
\]
Contiguity alone is insufficient. For a tile of $b$ iterations, the $k$ destination bands must be pairwise disjoint. The extra range of $D_0$ at the far end must also miss every other band. The compiler checks these conditions using differences between the offsets. A fixed inspection budget bounds the number of moves and instruction visits per candidate. Unrecognized loops retain their original semantics.

\paragraph{Transformation.}
Save the $b$ consecutive ranges of $D_1$ in a free scratch interval. Perform moves 2 through $k$ in their original order, widening each to $bw$ bytes. Restore the saved band to $D_0$. For negative strides each widened move starts at the lowest address of its band. Tiles execute in the original iteration order, with a shorter final tile if necessary. A singleton tail retains the original body.

\paragraph{Correctness.}
The original loop reads $D_0(i+1)$ before that iteration overwrites it. The transformed loop postpones all writes to $D_0$ until these reads have finished. The save protects $D_1$, and the band checks ensure that no other source is overwritten before it is read. Thus each tile has the same final managed contents as its scalar iterations. Induction on tiles gives equivalence for the loop. A full tile uses $k+1$ calls instead of $bk$.

\paragraph{Scratch lifetime.}
With blocking enabled, the scheduler puts a widest path first. The terminal executor saves all starts before consuming that path. Later paths may reuse the released prefix or unused suffix of scratch. An intermediate path must preserve the pending slice at the beginning of scratch. For a shared body we intersect the free intervals selected at all its call sites and require a common width. Blocking uses the largest whole number of iterations that fits, with a minimum of two. These checks take constant work per candidate under the fixed inspection limit.

The extra saves change the write bound. Let $B_{\rm loop}$ count units cumulatively saved by loop blocking and $H_c$ count those saved by widening emitted cycles. Each widened group adds its width once to $H_c$, across all its slices. Managed writes stay unchanged and the bound in Section~6 becomes $W\le V+2\Sigma_{\rm path}+Q+B_{\rm loop}+H_c$, with $\Sigma_{\rm path}=0$ for a single snapshot. In particular $A_D=1$ for the snapshot policy, and $A_D\le 1+\Sigma_{\rm path}/V$ for sequential reuse because at most one provisional managed write per processed unit remains to be charged. The peak capacity constraint is unchanged. For the equal-block exchange of Section~\ref{sec:representation}, $Q=B_{\rm loop}=\Sigma_{\rm path}=0$ and $H_c=V/2$, giving $A=1.5$ and $A_D=1$.

\subsection{Counting calls without executing the program}
Give each entry one invocation and visit records in decreasing index order, adding all contributions at shared children. A sequence passes its multiplicity to both children. A loop multiplies it by its iteration count. The sum at move instructions is the dynamic call count $C$. To count bytes at parameterized leaves, propagate also the sum of bound widths over all invocations. A new binding of $w$ replaces that sum by $w$ times the invocation count before loop multiplication.

To compute the peak scratch extent, also propagate the maximum bound
width over reachable invocations. Counts and sums alone cannot distinguish
widths $4,8$ from $6,6$. At a shared child, add the counts and sums and
take the larger maximum. A binding replaces the maximum by the bound
width for a nonempty set of calls. A positive repetition count multiplies
the count and sum but leaves the maximum unchanged. A zero-count loop
contributes nothing. For each reachable scratch operand, add its fixed offset to
the explicit length or the maximum inherited width, as appropriate.
The largest such end offset is the required capacity, or zero if no
reachable move uses scratch. This costs linear time in the program size
with sufficiently wide counters.

Every emitted move has at least one managed operand. Consequently the dynamic \texttt{MEMMOVE} count is exactly the contiguous transfer count $C$. Let $C_D,C_T,C_P$ count calls writing managed data, external scratch and a private word. Then $C=C_D+C_T+C_P$. Restores are already included in $C_D$. Logical amplification excludes private-word saves, but each such save contributes one transfer. Loop displacement changes only the managed base, so scratch offsets stay fixed. The private word and interpreter stack are accounted for separately.

For a general backend, count a move only if at least one operand is managed. The same traversal can sum the transferred lengths with a managed source to obtain $gR_D$ and with a managed destination to obtain $gW_D$. Each managed-to-managed move contributes to both byte sums but only once to $C$. These counters describe the logical program before any lowering into machine instructions.
\section{Evaluation}
\label{sec:evaluation}
We first evaluate the structure of the inputs and the size of the complete plan. We then compare schedules by their transfer counts and logical write volumes. The captured layouts illustrate why cyclic dependencies between whole records need not require staging. Synthetic permutations let us compare schedules when genuine cycles remain.

For measured execution times and the corresponding hardware and compiler settings, see the benchmark results accompanying the C++17 sample implementation at
\begin{center}
\url{https://github.com/shibatch/inplace-interval-relocation}
\end{center}
\subsection{Inputs and counting model}
We use ten synthetic layouts, three captured relocations and an additional Coprime rotation.
B denotes bytes, KiB denotes $2^{10}$ bytes and MiB denotes $2^{20}$ bytes. All synthetic offsets below are in bytes. A closed layout has identical source and destination unions. A partial layout has unequal unions.

\paragraph{Adjacent exchanges.}
Write $X(a,b)$ for the transformation $AB\mapsto BA$ with $|A|=a$
and $|B|=b$. Its input is $[(0,b,a),(a,0,b)]$. Put $m=2^{24}$.
\begin{center}
\small
\begin{tabular}{@{}ll@{}}
\toprule
Layout & Input and distinguishing property\\
\midrule
Equal swap & $X(m,m)$ gives $m$ independent two-cycles.\\
Skew swap & $X(m,1)$ moves the last byte to the front.\\
Near-equal swap & $X(m+1,m)$ has one cycle despite nearly equal widths.\\
Fibonacci swap & $X(9{,}227{,}465,14{,}930{,}352)$ uses consecutive Fibonacci numbers.\\
Coprime rotation & $X(2^{21},2^{21}-1)$ gives one cycle on $2^{22}-1$ bytes.\\
\bottomrule
\end{tabular}
\end{center}
Fibonacci swap forces many successive changes of winner in the
subtractive reduction. Coprime rotation begins with a width difference
of one, which leads to a long run of repeated contractions. The label
Coprime designates this particular test even though several other pairs
are also relatively prime.

\paragraph{Permuted blocks.}
The Three blocks layout moves $ABC$ to $CAB$, submitted as three records.
Their lengths in source order are $m+7$, $m/2+13$ and
$\lfloor m/3\rfloor+5$. Random $R$ permutes $R$ consecutive blocks for $R\in\{16,64,256,1024\}$. Each length is sampled uniformly from the
integers $2^{15}$ through $2^{20}$. The permutation preserves the order
of bytes within each block. Gaps 64 uses the same construction with
independent gaps of 0 through $2^{14}-1$ bytes before each block in
each row. The resulting source and destination unions differ.

To construct the triples, let $\pi_j$ be the index of the block placed
at destination position $j$. For lengths $\ell_i$ and gaps $u_i$ and
$v_j$ immediately before source block $i$ and destination position $j$,
respectively, set
\[
 s_i=u_i+\sum_{k<i}(u_k+\ell_k),\qquad
 d_{\pi_j}=v_j+\sum_{k<j}(v_k+\ell_{\pi_k}).
\]
Emit $(s_i,d_i,\ell_i)$ in source order. All gaps are zero except in
Gaps 64. Appendix~\ref{app:inputs} gives the exact generation order.
We abbreviate Equal swap, Fibonacci swap and Coprime rotation as Equal, Fibonacci and Coprime.

\paragraph{Captured layouts.}
Capture-254, Capture-261 and Capture-109 are partial relocations
from buffer logs of Vulformer, a language model inference engine, recorded in early December 2026.
The suffix gives the number of move records. Each layout spans four
memory pools. We map each pool to a disjoint portion of one address
space, preserving the overlaps within each pool. All three have cyclic
dependencies between whole records, although their individual
transfer units form only open paths. Section~\ref{sec:results-scc}
examines the consequence for the amount of temporary storage.
The measurement concerns the supplied relocations and excludes the
allocator's choice of placement. Appendix~\ref{app:sample} gives the
normalization procedure and the test inputs.
\paragraph{How to read the method names.}
The first three names denote settings of the same general planner.
The last two are comparison routines that execute directly without
building a plan.

\begin{description}
\item[Cycle.] Reduce completely. A private word holds a value while a
cycle is rotated. No external scratch is used.
\item[Snapshot.] Stop when the starts of all remaining paths fit in
scratch. Save those starts together, then copy backward along the paths.
Only the starts need to fit. Each moved destination is written once.
\item[Reuse.] On a closed layout, process one path slice at a time,
reusing the same slot. Pending values may be written back into the
array and moved again at a later stage. The last stage uses Snapshot.
\item[Full.] Save the entire original array in a second buffer. Copy each
requested range from that buffer to its destination. The buffer must
be as large as the array, regardless of the number of remaining paths.
If the array contains gaps outside $S\cup D$, this timing baseline
requires permission to read those gaps.
\item[Rotate.] Exchange two adjacent blocks. Swap equally sized portions
in tiles, shorten the unresolved block pair and repeat. Once the shorter
side fits, save it, shift the other side and restore the saved bytes.
\end{description}

For example, on Random 1024, Snapshot saves the starts of 833 paths
together in 4,090 bytes. Full saves all 555,226,614 bytes. Both write
every managed destination once. Reuse uses a 4,096-byte slot repeatedly
and can write a managed destination more than once.
The bounded schedules use a 4 KiB limit for Snapshot, Reuse and Rotate. Cycle needs no slot. Full is exempt from the limit.

\paragraph{Checks.}
For the snapshot policy we tested every permutation of one through four blocks of lengths 1 through 3 at every integer capacity from zero through the total length (18,729 combinations), plus 5,000 seeded cases allowing gaps. For sequential reuse we tested the same closed layouts at three capacities and 5,000 additional seeded closed layouts (11,381 combinations). Each test compares all final positions with a separate out-of-place specification. Small tests explicitly expand paths for validation. Validation storage is outside the payload accounting model.

\subsection{How costly is keeping records intact?}
\label{sec:results-scc}
Table~\ref{tab:scc} compares byte volumes for the same input records. We constructed the precedence graph by an endpoint sweep and cross-checked both staging totals against an independent all-pairs graph. We also verified the residual precedence order for both choices. A second checker reads the serialized certificate and checks every arc against the input intervals, every vertex budget and the final sum. The data are structural results. We do not time the Python graph routines.

\begin{table}[htbp]
\centering
\caption{Whole-record staging in bytes. $r$ is the number of nonidentity moves, $E$ the number of inter-record dependencies and $m$ the largest nontrivial SCC size. The optimum in Section~\ref{sec:bound} lies between the certificate and SCC-min.}
\label{tab:scc}
\resizebox{\linewidth}{!}{\begin{tabular}{lrrrrrr}
\toprule
Layout & $r$ & $E$ & $m$ & Certificate & SCC-min & SCC-all\\
\midrule
Skew swap & 2 & 2 & 2 & 1 & 1 & 16{,}777{,}217 \\
Fibonacci swap & 2 & 2 & 2 & 9{,}227{,}465 & 9{,}227{,}465 & 24{,}157{,}817 \\
Random 1024 & 1{,}024 & 2{,}047 & 1{,}024 & 18{,}221{,}127 & 184{,}227{,}154 & 555{,}226{,}614 \\
Gaps 64 & 64 & 124 & 64 & 4{,}746{,}623 & 10{,}879{,}290 & 36{,}601{,}945 \\
Capture-254 & 254 & 438 & 211 & 263{,}217{,}152 & 649{,}831{,}424 & 3{,}505{,}030{,}144 \\
Capture-261 & 261 & 423 & 201 & 183{,}332{,}864 & 592{,}565{,}248 & 3{,}527{,}783{,}424 \\
Capture-109 & 109 & 138 & 63 & 489{,}285{,}632 & 641{,}124{,}352 & 3{,}805{,}046{,}784 \\
\bottomrule
\end{tabular}}
\end{table}

A two-block exchange has one directed two-cycle in the record graph. Saving its shorter block attains the lower bound exactly. The skew exchange therefore needs only one byte and three calls under SCC-min. By contrast, the Fibonacci exchange requires 9,227,465 bytes in this model. Splitting allows a schedule under a 4 KiB limit but requires substantially more calls. Whole-record scheduling is attractive when the smaller block fits.

The whole-record comparison uses submitted boundaries. For Random 1024 all vertices lie in one SCC. SCC-min saves 570 records and would issue 1,594 calls if 184,227,154 scratch bytes were available. The certificate rules out a 4 KiB whole-record schedule even with optimal selection. It does not imply that the greedy volume is necessary. The unit graph contains eight genuine cycles, the longest with 308,962,170 edges. This input exercises the cycle machinery.

\subsection{When a record cycle disappears}
The three captures have large record components, yet each has zero genuine cycles. For example, the 211-record component of Capture-254 admits a certificate of 263,217,152 bytes in the whole-record model. Its 109,882,368 open paths can instead be executed in 74 waves without external scratch. Table~\ref{tab:waves} shows the same separation in all three captures and one synthetic layout.

\begin{table}[htbp]
\centering
\caption{Open layouts at a 4 KiB limit. Reverse waves cover all real moves on these inputs with zero scratch. The first-return column excludes this shortcut. The two rightmost columns count all executed memory moves specified by the programs.}
\label{tab:waves}
\small
\begin{tabular}{lrrrr}
\toprule
Layout & Open paths & Waves & Wave calls & First-return calls\\
\midrule
Gaps 64 & 499{,}975 & 496 & 9{,}033 & 4{,}184{,}656 \\
Capture-254 & 109{,}882{,}368 & 74 & 3{,}132 & 406{,}990{,}257 \\
Capture-261 & 53{,}232{,}128 & 59 & 2{,}326 & 273{,}309{,}428 \\
Capture-109 & 21{,}144{,}728 & 142 & 1{,}823 & 162{,}824{,}642 \\
\bottomrule
\end{tabular}
\end{table}

The difference is consequential for interpreting the experiment. On these inputs the low call counts come from splitting at free destinations. They do not establish a practical need for staging long cycles. Conversely, on a closed layout there are no free destinations from which this procedure could start. Our evidence for that case comes from synthetic exchanges. The sample of three logged layouts does not establish how frequently either case occurs in other allocators.

\subsection{Sensitivity to the number and size of intervals}
\label{sec:size-study}
For each $R$ in Table~\ref{tab:scale} we generated four families of contiguous permutations. The first uses unit lengths. The next two use independent uniform integer lengths in $[1,8]$ and $[1,65536]$. The last chooses $R-1$ distinct internal cuts of a 16 MiB interval uniformly. For each family we shuffle the block order until no original start remains fixed. The five seeds are 100 through 104. We report the trial with median complete-plan size, along with its ratio of records to moved bytes. This is a count ratio, not a ratio of storage bytes.

\begin{table}[htbp]
\centering
\caption{Complete reduction at one byte per unit. $P$ counts path nodes and cycle descriptors. Each pair of columns uses the same trial.}
\label{tab:scale}
\resizebox{\linewidth}{!}{\begin{tabular}{r rr rr rr rr}
\toprule
&\multicolumn{2}{c}{Unit}&\multicolumn{2}{c}{1--8 bytes}&\multicolumn{2}{c}{1--65,536 bytes}&\multicolumn{2}{c}{16 MiB total}\\
\cmidrule(lr){2-3}\cmidrule(lr){4-5}\cmidrule(lr){6-7}\cmidrule(lr){8-9}
$R$ & $P$ & $P/V$ & $P$ & $P/V$ & $P$ & $P/V$ & $P$ & $P/V$\\
\midrule
16 & 32 & 2.00000 & 98 & 1.48485 & 484 & 0.00137 & 780 & 0.00005 \\
64 & 128 & 2.00000 & 362 & 1.24828 & 2{,}442 & 0.00143 & 2{,}792 & 0.00017 \\
256 & 512 & 2.00000 & 1{,}450 & 1.25433 & 10{,}232 & 0.00122 & 10{,}656 & 0.00064 \\
1{,}024 & 2{,}048 & 2.00000 & 5{,}866 & 1.28079 & 40{,}906 & 0.00124 & 37{,}532 & 0.00224 \\
4{,}096 & 8{,}192 & 2.00000 & 23{,}584 & 1.27820 & 161{,}766 & 0.00123 & 128{,}386 & 0.00765 \\
\bottomrule
\end{tabular}}
\end{table}

For example, rearranging \texttt{ABCD} into \texttt{CADB} takes four input triples $(0,1,1)$, $(1,3,1)$, $(2,0,1)$ and $(3,2,1)$. No adjacent pair of source bytes maps to consecutive destinations in the same order. In contrast, a one-byte left rotation of $n>1$ bytes needs only $(1,0,n-1)$ and $(0,n-1,1)$. The displacement alone does not determine the input size.

For unit permutations without fixed points or mergeable neighbors, $P=2R$ exactly. Each initial record creates a leaf. Each removal then creates either one concatenation or one group descriptor. No strict contraction is possible. With $V=R$, the input is already an explicit unit permutation and the DAG offers no reduction in the number of records relative to that input. Even the 1--8 byte family has more than one plan record per byte in all five median trials. A compact direct permutation representation is a natural alternative in this regime.

The same argument gives $P=2R$ for any permutation of $R$ equal-width blocks without fixed points, provided no boundaries merge. With block width $b$ bytes, $V=Rb$ and $P/V=2/b$. For the same permutation of 4,096 blocks (seed 100), changing $b$ from 1 to 4,096 increases the payload from 4 KiB to 16 MiB while both plans contain 8,192 records. The compiled programs have 8,208 and 8,216 instructions respectively, each with eight entry references. The compiled programs remain similar in size despite the change in block width. A scratch limit does not cap planning memory.

For the wider uniform family the median $P/R$ at $R=4096$ is 39.5. Under fixed total volume the record density rises as the input becomes more fragmented. In a separate experiment we multiplied every offset and length of Random 1024 by 1, 10 and 100. The moved volume grows from 555,226,614 to 55,522,661,400 bytes, while $P$ remains 52,000. This invariance applies to the dependency graph. The executable instruction count can change with word-sized slices. These samples do not show that the worst-case bound is tight.
\subsection{Transfer counts with no excess managed writes}
Table~\ref{tab:program} compares compiled programs at $E_D=0$. Cycle uses complete reduction and no external scratch. Snapshot stops when the active domain fits in 4 KiB. Both use the same compiler, including translation fusion and loop blocking, and a 64-bit private word. Unblocked is Snapshot with blocking and widest-first ordering disabled. We disable the reverse-wave shortcut to isolate first-return execution. For Capture-254, Table~\ref{tab:waves} gives the much shorter wave schedule. The additional Coprime rotation exchanges adjacent blocks of $2^{21}$ and $2^{21}-1$ bytes.

\begin{table}[htbp]
\centering
\caption{Compiled schedules with $A_D=1$. Stored instruction count $J$ and entry count $N_{\rm entry}$ describe program size. $C_D$, $C_T$ and $C_P$ count transfers to managed memory, scratch and private storage, respectively. They sum to $C$.}
\label{tab:program}
\resizebox{\linewidth}{!}{\begin{tabular}{llrrrrrr}
\toprule
Layout & Policy & $J$ & $N_{\rm entry}$ & $C_D$ & $C_T$ & $C_P$ & $C$\\
\midrule
Equal swap & Cycle & 7 & 1 & 4{,}194{,}304 & 0 & 2{,}097{,}152 & 6{,}291{,}456 \\
Equal swap & Snapshot & 7 & 1 & 8{,}192 & 4{,}096 & 0 & 12{,}288 \\
Skew swap & Cycle & 8 & 1 & 3 & 0 & 1 & 4 \\
Skew swap & Snapshot & 8 & 5 & 4 & 2 & 0 & 6 \\
Fibonacci swap & Cycle & 92 & 1 & 24{,}157{,}817 & 0 & 1 & 24{,}157{,}818 \\
Fibonacci swap & Snapshot & 72 & 6 & 17{,}711 & 2 & 0 & 17{,}713 \\
Random 1024 & Cycle & 52{,}242 & 7 & 554{,}869{,}529 & 0 & 7 & 554{,}869{,}536 \\
Random 1024 & Snapshot & 74{,}337 & 2{,}499 & 202{,}276{,}698 & 833 & 0 & 202{,}277{,}531 \\
Capture-254 & Cycle & 17{,}493 & 12 & 1{,}005{,}785{,}088 & 0 & 0 & 1{,}005{,}785{,}088 \\
Capture-254 & Snapshot & 23{,}096 & 690 & 406{,}990{,}027 & 230 & 0 & 406{,}990{,}257 \\
Coprime rotation & Cycle & 11 & 1 & 4{,}194{,}303 & 0 & 1 & 4{,}194{,}304 \\
Coprime rotation & Unblocked & 11 & 6 & 4{,}186{,}115 & 2 & 0 & 4{,}186{,}117 \\
Coprime rotation & Snapshot & 23 & 6 & 1{,}027 & 514 & 0 & 1{,}541 \\
\bottomrule
\end{tabular}}
\end{table}

On Fibonacci swap, a snapshot of just 2,584 bytes reduces $C$ from 24,157,818 to 17,713. Random 1024 still requires 202,277,531 transfers. Here 833 active paths share 4,090 bytes. Narrow paths can carry long chains of dependent copies. Increasing the number of paths that fit in one snapshot does not ensure wide transfers.

On Skew swap, translation fusion reduces the snapshot schedule from 16,773,123 individual managed ranges to four managed transfers plus two saves. Cycle uses just four transfers in total. The larger buffer is an option, not a requirement.

\paragraph{Coprime rotation.}
With blocking and the accompanying widest-first ordering disabled, the snapshot program issues 4,186,117 calls. After consuming a 4,095-byte path, the executor still owes one byte to the other path. The released 4,095 bytes can serve as the temporary band for 511 full tiles and a 511-byte tail. Each tile uses three calls. Five calls outside these tiles bring the total to 1,541. Scratch writes rise from 4,096 to 2,097,152 bytes and the inclusive ratio $A$ rises from 1.00098 to 1.50000. Both programs have $E_D=0$ and the same 4 KiB capacity. The transformation depends only on the loop body, its stride and available space. The compiler does not test for a two-block input.

\subsection{Transfer counts under an excess-write budget}
The preceding comparison forbids provisional managed writes. Let $\varepsilon$ be the allowed fraction of additional writes relative to $V$. We now allow $E_D\le\varepsilon V$ on closed layouts. A path can release scratch for the next path by storing a pending value back at its start. This can increase $W_D$ even though the scratch capacity stays fixed. We ask how many transfers this relaxation saves.

\begin{table}[htbp]
\centering
\caption{Random 1024 with 555,226,614 moved bytes and a 4 KiB limit. Intermediate stopping thresholds are in KiB of active volume. None designates Snapshot. Slashes separate successive Reuse thresholds in execution order. Peak is the largest occupied scratch extent. The final 4 KiB step is implicit. $C$ includes every save and restore after compilation.}
\label{tab:reuse}
\resizebox{\linewidth}{!}{\begin{tabular}{lrrrrr}
\toprule
Thresholds & Peak (B) & $C$ & $E_D$ (B) & $A_D$ & $A$\\
\midrule
None & 4{,}090 & 202{,}277{,}531 & 0 & 1.0000000 & 1.0000074 \\
64 & 4{,}090 & 16{,}871{,}568 & 65{,}504 & 1.0001180 & 1.0002433 \\
256 & 4{,}096 & 4{,}457{,}293 & 262{,}123 & 1.0004721 & 1.0009516 \\
1024 & 4{,}096 & 1{,}514{,}574 & 1{,}048{,}186 & 1.0018879 & 1.0037831 \\
4096 & 4{,}096 & 1{,}852{,}507 & 4{,}192{,}600 & 1.0075512 & 1.0151097 \\
1024/64 & 4{,}096 & 1{,}188{,}321 & 1{,}112{,}320 & 1.0020034 & 1.0040141 \\
4096/256/32 & 4{,}096 & 392{,}537 & 4{,}474{,}562 & 1.0080590 & 1.0161253 \\
16384/1024/64 & 4{,}096 & 263{,}639 & 17{,}786{,}267 & 1.0320342 & 1.0640759 \\
\bottomrule
\end{tabular}}
\end{table}

Table~\ref{tab:reuse} varies the stopping thresholds. For example, 4,096 KiB is a target for the remaining domain during reduction. The executor still handles at most 4 KiB per slice. The first row gives the snapshot baseline. All other rows use sequential reuse. We report compiled transfers throughout, including moves introduced by blocking.

With an allowance of 1\% extra managed writes, the smallest $C$ among these candidates is 392,537 at thresholds of 4,096, 256 and 32 KiB. This uses 4,474,562 extra managed bytes, about 0.806\% of $V$. The program contains 80,351 instructions and 5,768 entry references. Its 388,024 managed transfers and 4,513 saves together reduce the transfer count by a factor of about 515 relative to the baseline. The last row reduces $C$ further to 263,639 but exceeds the allowance. The single threshold of 4,096 KiB yields more transfers and more excess writes than 1,024 KiB. These examples do not establish an optimal threshold rule.

\subsection{Managed writes and cumulative scratch writes}
Table~\ref{tab:account} uses the same three intermediate thresholds of 4,096, 256 and 32 KiB for all Reuse rows. It separates the cost of rewriting managed addresses from that of writing scratch. For Coprime rotation, blocking increases scratch writes by 2,093,056 bytes under the snapshot policy. Every managed byte is still written exactly once. The sequential policy also writes provisional values into the managed region, raising $A_D$ to 1.0625. In Random 1024, about half of the additional writes under reuse go to each region.

\begin{table}[htbp]
\centering
\caption{Transfers and logical writes with 4 KiB of scratch. Rotate specializes adjacent block exchanges. The other rows use the general planner. $W_D$ and $W_T$ are in bytes. Both ratios use the same initial volume $V$.}
\label{tab:account}
\resizebox{\linewidth}{!}{
\begin{tabular}{llrrrrr}
\toprule
Layout & Method & $C$ & $W_D$ & $W_T$ & $A_D$ & $A$\\
\midrule
Equal swap & Rotate & 12{,}288 & 33{,}554{,}432 & 16{,}777{,}216 & 1.0000000 & 1.5000000 \\
Equal swap & Snapshot & 12{,}288 & 33{,}554{,}432 & 16{,}777{,}216 & 1.0000000 & 1.5000000 \\
Equal swap & Reuse & 12{,}288 & 33{,}554{,}432 & 16{,}777{,}216 & 1.0000000 & 1.5000000 \\
\addlinespace[2pt]
Fibonacci swap & Rotate & 17{,}715 & 48{,}308{,}869 & 24{,}153{,}636 & 1.9997200 & 2.9995469 \\
Fibonacci swap & Snapshot & 17{,}713 & 24{,}157{,}817 & 2{,}584 & 1.0000000 & 1.0001070 \\
Fibonacci swap & Reuse & 7{,}774 & 27{,}907{,}470 & 3{,}752{,}237 & 1.1552149 & 1.3105368 \\
\addlinespace[2pt]
Coprime rotation & Rotate & 1{,}539 & 6{,}291{,}454 & 2{,}097{,}152 & 1.4999999 & 2.0000000 \\
Coprime rotation & Snapshot & 1{,}541 & 4{,}194{,}303 & 2{,}097{,}152 & 1.0000000 & 1.5000001 \\
Coprime rotation & Reuse & 1{,}552 & 4{,}456{,}448 & 2{,}101{,}248 & 1.0625003 & 1.5634769 \\
\addlinespace[2pt]
Random 1024 & Snapshot & 202{,}277{,}531 & 555{,}226{,}614 & 4{,}090 & 1.0000000 & 1.0000074 \\
Random 1024 & Reuse & 392{,}537 & 559{,}701{,}176 & 4{,}478{,}661 & 1.0080590 & 1.0161253 \\
\bottomrule
\end{tabular}}
\end{table}

\paragraph{Holding transfer count nearly fixed.}
For Equal, all three schedules exchange 4,096 pairs of tiles. For Fibonacci, Rotate performs 17,715 transfers and writes almost three times the payload volume including scratch. Snapshot makes just two fewer transfers but writes almost exactly one payload volume. Reuse cuts the transfer count to 7,774 at the cost of 15.52\% extra managed writes. For Coprime, Snapshot makes two more transfers than Rotate while avoiding 2,097,151 managed bytes of additional writes. A limit of one managed write per moved unit admits Snapshot and excludes Rotate on these two inputs. For example, on a GPU with private staging, $W_D$ counts the logical writes requested of global memory. This budget can matter when other kernels share the memory system. It does not predict physical traffic or latency.

For comparison, Full on a closed layout with no identities or gaps gives $A_D=1$ and $A=2$. The managed ratio alone cannot distinguish that policy from the 4 KiB snapshot. The scratch column exposes the difference.

\paragraph{Independent checks.}
For the three adjacent exchanges in Table~\ref{tab:account}, a separate counting build executes Rotate. It counts each transfer once and classifies writes by destination. We ran both compiled policies through the same counter, checked the counts against the plans and verified every output byte for all nine runs.

The three Equal swap schedules also agreed on the source, destination and length of every transfer in execution order. Appendix~\ref{app:sample} gives the verification procedure.
\subsection{Transfer counts and write amplification across schedules}
\label{sec:policy}
Table~\ref{tab:policies} compares the basic algorithm with its two variants using the same executor. Cycle performs complete reduction and uses no external payload scratch. Snapshot and Reuse have the same 4 KiB limit. Reuse uses the three intermediate thresholds of Table~\ref{tab:account}.

\begin{table}[htbp]
\centering
\caption{Logical costs of the three schedules. $A$ includes writes to both managed memory and scratch. $A_D$ counts only managed writes. $C$ counts transfers, including saves and restores.}
\label{tab:policies}
\begin{tabular}{llrrr}
\toprule
Input & Schedule & $A$ & $A_D$ & $C$\\
\midrule
Coprime rotation & Cycle & 1.0000000 & 1.0000000 & 4,194,304 \\
Coprime rotation & Snapshot & 1.5000001 & 1.0000000 & 1,541 \\
Coprime rotation & Reuse & 1.5634769 & 1.0625003 & 1,552 \\
Fibonacci swap & Cycle & 1.0000000 & 1.0000000 & 24,157,818 \\
Fibonacci swap & Snapshot & 1.0001070 & 1.0000000 & 17,713 \\
Fibonacci swap & Reuse & 1.3105368 & 1.1552149 & 7,774 \\
Random 16 & Cycle & 1.0000000 & 1.0000000 & 8,947,245 \\
Random 16 & Snapshot & 1.0004208 & 1.0000000 & 804,380 \\
Random 16 & Reuse & 1.7052197 & 1.3523995 & 7,104 \\
Skew swap & Cycle & 1.0000000 & 1.0000000 & 4 \\
Skew swap & Snapshot & 1.0002441 & 1.0000000 & 6 \\
Skew swap & Reuse & 1.0002445 & 1.0000002 & 15 \\
Equal swap & Cycle & 1.0000000 & 1.0000000 & 6,291,456 \\
Equal swap & Snapshot & 1.5000000 & 1.0000000 & 12,288 \\
Equal swap & Reuse & 1.5000000 & 1.0000000 & 12,288 \\
\bottomrule
\end{tabular}
\end{table}

\paragraph{Extra writes confined to scratch.}
In Coprime rotation, Snapshot increases $A$ from 1 to approximately
1.5 while $A_D$ remains one. Blocking reduces the transfer count from
4,194,304 to 1,541. Reuse adds provisional writes without a further
reduction in transfers. Equal swap illustrates a different mechanism.
The cycle group already exists before any snapshot is taken. Widening
its exchanges accounts for the entire reduction in calls.

\paragraph{Provisional managed writes.}
For Random 16, Reuse reduces the transfer count from 804,380 to
7,104 relative to Snapshot, at the cost of about 35.2\% more managed
writes. For Fibonacci swap the corresponding counts are 17,713 and
7,774, with about 15.5\% more managed writes. On Skew swap, Cycle
already needs only four transfers. Both variants increase the count.

\paragraph{Effect of input boundaries.}
In Three blocks, $A$ and $B$ both shift by $|C|$. Normalization expresses the same relocation as $X(25{,}165{,}844,5{,}592{,}410)$. Compiling the original three records separately gives 30,713,245 Snapshot transfers and 2,800,339 Reuse transfers. With two records these counts fall to 8,213 and 8,214. The changed reduction exposes wider copies. Snapshot still has $A_D=1$, while $A$ rises from 1.00013 to 1.09091. Random 16, 64 and 256 reduce to 15, 62 and 254 records, respectively. Random 1024 retains all records.

\section{Practical optimizations for GPU execution}
\label{sec:gpu}
Consider two independent exchanges of equal-sized intervals. A sequential
executor can use one temporary interval $T$ for both exchanges:
\[
\begin{array}{llll}
 1.&X\to T,&Y\to X,&T\to Y,\\
 2.&U\to T,&Q\to U,&T\to Q.
\end{array}
\]
Here the four managed intervals are disjoint. Within a row, reversing
the first two copies would destroy the value to be saved. Across rows,
writing $U$ to $T$ too early would destroy the saved $X$. The second
dependency arises solely from the choice to share storage. It disappears
if each worker can keep its saved value privately.

This example separates two decisions in the standalone Vulkan
implementation. The \emph{scheduler} chooses an order of moves and
accounts for their storage and writes. The \emph{recorder} translates
that order into Vulkan commands. It may combine operations or eliminate
a temporary store after checking its uses. A dispatch is one command
that launches a grid of shader invocations. A workgroup is a subset of
that grid whose invocations can synchronize and share local storage.
We call one invocation a lane. The policy called \emph{Auto} in
Section~\ref{sec:device} makes both decisions.

For the example above, the six individual copies form a dependency chain through
$T$. The standard chain shader can issue one dispatch per row.
The cooperative recorder, called \emph{Bands}, can issue one dispatch
for both rows when it can remove the shared temporary. The following
sections explain the conditions for each step. The example illustrates
the transformations available to the recorder. Auto uses a higher
threshold than two exchanges to justify the cost of preparing Bands.

\subsection{From compressed paths to parallel work}
\label{sec:gpu-paths}
The host normalizes the relocation in four-byte words and constructs
the complete reduction of Section~4. The input fixes the mapping, the
external scratch capacity $K$ in words and an amplification limit
$A_{\max}\ge 1$. For $V$ moved words, the allowance for writes beyond
the final destinations is $B=\lfloor(A_{\max}-1)V\rfloor$ words.

\paragraph{Traversing the DAG directly.}
The Vulkan cursor follows real edges forward, carrying the current
value privately. Before overwriting an interior destination, the worker
reads its old value for the next edge. At the last edge it simply
stores the carried value. This implements the same mapping as the
backward copy order of the interval program. Virtual edges need no store. A closed cycle needs a
private saved value. For an unsplit short cycle the host can supply
the addresses directly, avoiding repeated graph navigation.
A cursor keeps the command list short even for very deep paths, but a
single long path leaves a single worker with a serial sequence of loads
and stores. The executor can split it into segments. It first saves
the values that cross cuts, then allows the segments to run in parallel.
The host uses a binary search for the smallest segment length limit
whose boundary saves fit both $K$ and $B$. Without those saves, the
original traversal is still available.

\paragraph{Exposing contiguous transfers on open paths.}
The reverse waves of Section~\ref{sec:wave} collect the destinations
that can be filled together. Adjacent positions with the same translation
can then use a contiguous copy. For example, if $n$ disjoint paths
each have three edges and equal translations at corresponding steps,
three waves can move three contiguous bands of $n$ words, provided the
paths are adjacent in the same order at each step. The GPU no longer
needs to interpret a path for every word. A dependency between waves
remains because the next wave can overwrite sources just read.

A shift by one word illustrates the opposite extreme. An elementary
wave frees just one more word. The implementation can instead emit an
overlapping \emph{Move} when the selected source covers every still
needed value in its own destination and no other pending source is
clobbered. The Move itself preserves the read-before-write order
(Section~\ref{sec:gpu-tile}). The host sorts sources once and updates
the surviving pieces in source order across waves.

The original Vulformer executor limited the number of waves according
to open volume. For $U$ words on open paths and a reference workgroup
width of $q$ words, its limit was
$\min(256,\max(128,\lfloor U/q\rfloor))$. The measured standalone port limits the work of
constructing them instead. It allows 1,048,576 pending-interval
visits and 16,384 candidate intersections, and checks the movement
command bound separately. A successful trial covers all open paths.
Any genuine cycles use a separate DAG partition. A failed trial
leaves the complete mapping available for another schedule.

\subsection{Choosing checkpoints and parallelizing overlapping moves}
\label{sec:gpu-tile}
Section~\ref{sec:variants} permits a range of checkpoints. Spending the
whole grant on path starts can leave no room to parallelize a long
overlapping Move. Conversely, reserving too much for Moves can force
further reduction and leave many narrow transfers.

\paragraph{From displacement chains to tiles.}
A shift by $d>0$ words has at most $d$ independent chains, one for each
residue modulo $d$. For a right shift each chain must run from high
addresses to low addresses. To see how to expose more work, divide a
right shift by one word into four equal tiles. Before any tile writes,
save the last source word of each of the first three tiles. The next
tile's first store could otherwise destroy that word. With these three
values saved, all four tiles can run concurrently. A left shift reverses
the direction and saves the opposite ends.

For a Move of $n$ words with tile width $b>d$, the first dispatch
saves $d\lfloor(n-1)/b\rfloor$ boundary words. A second dispatch
moves the tiles. Within a tile, lanes first load a stripe into workgroup
memory, synchronize, write the stripe and synchronize before reusing
the space. Stripes proceed in the safe direction. Each workgroup uses
8~KiB of local storage. A workgroup barrier cannot protect values
needed by another workgroup, which is why the boundary saves precede
the tile dispatch. If staging is unaffordable the standard path follows
the displacement chains.

\paragraph{Dividing the grant.}
For long input shifts with small displacement the host reserves space
for boundaries, capped at a quarter of $K$. Let $k$ be the capacity
left for the ordered program. Snapshot can stop when the active starts
fit in $k$. For a closed permutation and $k>0$, the host also generates
up to eight Reuse thresholds $2k,8k,32k,\ldots$ no larger than
$\min(V,B)/2$, visited in decreasing order. Reuse then sets aside a
further $\min(\lfloor k/8\rfloor,\lfloor V/4096\rfloor)$ words for
short shifts that may emerge during reduction. These thresholds scale
with the grant. Section~\ref{sec:evaluation} uses fixed checkpoints
for the CPU comparisons.

Let $P_s$ be the ordered program's peak scratch use before tile staging,
$W_T^{\rm prog}$ its cumulative scratch writes and $T_i$ the boundary
words saved for Move $i$. The program retains the low end of scratch.
Successive Moves reuse the space above it. The host enforces
\[
 P_s+\max_i T_i\le K,\qquad
 E_D+W_T^{\rm prog}+\sum_i T_i\le B ,
\]
taking an empty maximum as zero. A second save to the same slot
consumes write allowance again. The first inequality alone would miss
that cost. In a wave schedule the closed partition runs separately and
can reuse the space released by the Moves.

\subsection{Standard recording and dependent copy chains}
\label{sec:gpu-chain}
The compiler in Section~\ref{sec:block} widens adjacent iterations of a
loop. A separate optimization applies to consecutive copies even in
the absence of a loop. Call a list of equal-width copies a \emph{chain}
if each destination after the first is exactly the preceding source.
For example,
\[
 X\to T,\quad Z\to X,\quad Y\to Z,\quad T\to Y .
\]
The standard recorder checks that the bands are pairwise disjoint
apart from an optional final return to the first destination. A partial
overlap could make one offset depend on a different offset and ends the
chain. The check uses backing identities and byte ranges.

For each offset $j$, one lane writes $X[j]$ to $T[j]$, then $Z[j]$ to
$X[j]$, then $Y[j]$ to $Z[j]$, and finally the saved value to $Y[j]$.
The lane can forward its first store on the final read. It still writes
$T[j]$. Each offset is independent, so program order within a lane
replaces the dependencies between separate GPU commands. Dependencies
before and after the dispatch remain. Neither the logical copy count $C$
nor the number of external stores changes.

The shader accepts two through fourteen links. Two 32-bit counts and
up to fifteen 64-bit addresses fit in 128 bytes of push constants.
An isolated nonoverlapping copy can use a native transfer. The standard
recorder can also gather independent regions for one buffer pair into
a single native command. Each chain dispatch, however, carries only one
address list. Thousands of small chains can leave the GPU executing
many short dispatches, each with few active lanes.

\subsection{Bands: executing independent interval operations together}
\label{sec:bands}
A \emph{band} is a contiguous interval whose offsets participate in the
same operation. Bands keeps that interval representation on the GPU.
It replaces the single address list in the standard chain dispatch
with a table of descriptors for independent operations. A dispatch can
now span chains with different widths, lengths and addresses. The host
does not have to expand the permutation into one record per word.

\paragraph{Removing a dependency caused by scratch reuse.}
Return to the two exchanges at the start of Section~\ref{sec:gpu}.
In a multistage Reuse program the recorder recognizes a save to the
beginning of scratch, a sequence of equal-width disjoint managed bands
and a final restore from that slot. For the first exchange, a lane
executes
\[
 r\gets X[j],\qquad X[j]\gets Y[j],\qquad Y[j]\gets r .
\]
The private value $r$ replaces the external save. The second exchange
has its own private values. The two rotations now touch disjoint
addresses and can share one dispatch. For two exchanges of width $w$
words, both implementations perform $4w$ managed writes. The standard
chains additionally write $2w$ words to scratch and the recognized
rotations write none. The removal preserves provisional managed stores
required by subsequent Reuse stages.

This substitution would be wrong if a later instruction read the
discarded scratch value. After eliding a run of saves the compiler
resets the extent of scratch known to be initialized. Every subsequent
scratch read must lie in a prefix covered by fresh writes. If the check
fails, the recorder abandons the cooperative program. The original scratch grant remains available throughout.

\begin{center}
\small
\begin{tabular}{@{}lrrr@{}}
\toprule
Two exchanges of width $w$ & Commands & Managed writes & Scratch writes\\
\midrule
Individual copies & 6 & $4w$ & $2w$\\
One chain per exchange & 2 & $4w$ & $2w$\\
One batch of private rotations & 1 & $4w$ & 0\\
\bottomrule
\end{tabular}
\end{center}
These counts assume one command per individual copy and exclude
barriers. They describe the same six input transfers at three levels
of implementation. The last row is legal only after proving that
the two uses of $T$ can be eliminated.

\paragraph{Distinguishing two meanings of a closed address list.}
The same list of managed addresses can describe a rotation or an
ordered chain. In the rotation $X\gets Y,\ Y\gets Z,\ Z\gets X$,
the last assignment requires the \emph{old} $X$. In three sequential
copies with those operands it requires the \emph{new} $X$, namely the
original $Y$. A descriptor flag tells the lane whether to retain the
old first destination or the first value stored. Equal addresses
alone would be insufficient to select the operation.

\paragraph{Forming a batch.}
The recorder scans in program order and tracks all occupied ranges,
including read-only bands and any scratch that remains explicit.
Before adding an operation that intersects an occupied range, it
closes the batch. This conservative rule can separate two harmless
reads, but ensures that operations in one batch can be issued in any
order. A change between rotations and ordinary chains also closes the
batch. A self-overlapping Move is handled separately. In a reverse wave
the recorder batches independent copies and closes the batch at the
wave boundary. It never combines two successive waves merely because
their widths agree.

\paragraph{Assigning workgroups.}
A descriptor contains a starting workgroup index, a width in words,
an index into the address list and flags encoding the operation and
access width. Let $w_i$ be the width of operation $i$, $v_i$ the
number of words handled by a lane and $p=128$ the workgroup size used
by Auto. The host assigns consecutive logical workgroups using
\[
 g_0=0,\qquad
 g_{i+1}=g_i+\left\lceil\frac{w_i}{p\,v_i}\right\rceil .
\]
A group with index $g$ finds its descriptor by binary search for the
last $g_i\le g$. Lane $\ell$ starts at word
$v_i((g-g_i)p+\ell)$. The lanes of a chain group cooperatively load
one address list into shared memory. Each active lane then follows
that list at its own offset. A wave copy needs only two addresses
and no shared list or workgroup barrier.

For example, an aligned 1,024-word rotation with $v_0=4$ occupies
groups 0 and 1. A disjoint 300-word rotation with a band at offset 4 modulo 16 ($v_1=1$) occupies
groups 2 through 4. In group 4 only 44 lanes have work. The two
rotations share a dispatch without padding their data to a common
width. Idle lanes in the last group, descriptor lookup and metadata
preparation are costs of this choice. A few wide transfers can already
fill the device without this machinery.

\paragraph{Vector access and short shifts.}
Bands uses four words per lane for a chain when all addresses are
16-byte aligned and its width is a multiple of four words. Otherwise
it uses one word per lane. An aligned wave copy can also use vectors
for a nonmultiple width because one lane can handle its final one to
three words independently. This tail rule also enforces the access
bounds of Section~\ref{sec:footprint}. For instance, a five-word copy
at aligned addresses uses one vector and one scalar. Rounding up to
two vectors could read or overwrite three words owned by another
operation. Likewise, grouping transfers into one dispatch retains the
individual ranges even when a gap lies between them. For a long untiled shift with very few
residue chains, Bands can instead stream successive stripes through
the shared memory of one workgroup. This exposes parallel accesses
within a stripe even for a displacement of one word. Stripe order
remains serial.

\subsection{Automatic schedule and recorder selection}
\label{sec:auto}
Auto first chooses a schedule, then tests whether to use Bands.
It does not time competing executions on the input. The following
pseudocode describes the default standalone policy for nonempty
normalized input. An empty mapping requires no movement.

\begin{quote}
\small
\begin{tabbing}
\quad\=\quad\=\quad\=\quad\=\kill
Build the complete DAG and count open units and closed cycle lengths.\\
If there are open paths, try reverse waves within the search bounds.\\
\>If successful, keep the waves and a DAG partition for any cycles.\\
If no schedule was selected and $K>0$ and $B>0$:\\
\>If paths are open or the longest closed cycle has more than eight edges:\\
\>\>Form a Snapshot candidate. For a closed input also try eligible Reuse stops.\\
\>\>Rank feasible summaries by transfers, then writes, then prefer Snapshot.\\
\>\>Expand the winner, account for tile saves and group standard chains.\\
\>\>Keep it if expansion and command bounds hold.\\
If still unselected, partition the complete DAG.\\
If the selected schedule passes a Bands rule, try cooperative recording.\\
\>If accepted, return the cooperative command list.\\
Return the standard recording of the selected schedule.
\end{tabbing}
\end{quote}

\paragraph{What is bounded at each step.}
The ordered compiler propagates counts through shared instructions
before expansion. Ranking uses logical transfers and total logical
writes in the candidate summaries, before adding Move boundaries or
eliding scratch stores. The host then checks the physical command
bound after grouping standard chains. Each chain counts once, while a
tiled Move needs two dispatches. A candidate exceeding 16,384 movement
commands can therefore fall back to the DAG even when its write count
is low. Conversely, many logical transfers can pass that limit after
grouping. Barriers are counted separately. The implementation splits
long command lists into submissions with at most 1,024 movement commands
and waits for each fence. Reducing command count can thus remove host
waits as well as GPU launch overhead.

\paragraph{When Auto tries Bands.}
The measured policy uses the following empirical thresholds. Counts
refer to the schedule before cooperative recording. Long runs of
chains can amortize the descriptor table. In waves the number of
regions measures the available work, and the run length indicates how
many copies share a buffer pair. The third rule targets low parallelism
within a single shift.
\begin{itemize}
\item For Reuse, require at least 64 standard chain dispatches.
\item For waves with no remaining DAG segments, let $N$ count
nonoverlapping copy regions and $R_p$ count contiguous runs with the
same source and destination buffer pair, restarting at each wave or
intervening Move. Require $N\ge64$ and $N\ge2R_p$.
\item Alternatively, for a wave schedule consisting of one untiled
overlapping Move, require at least 4,096 words and displacement below
128 words. This selects the shared stripe implementation.
\end{itemize}
Snapshot, a pure DAG and mixed wave/DAG schedules use standard recording
under Auto. The optional Uniform experiment partitions cycles into
equal-sized pieces and is outside Auto. If the cooperative program
cannot be formed or exceeds the command bound, the recorder retains
the selected schedule and uses its standard encoding. This fallback
differs from rejecting an ordered schedule and choosing the DAG.
All choices precede destructive execution. The recorder checks that
the emitted program respects the authorized scratch extent and writes.

The thresholds predict when grouping will pay for its setup cost.
Changing them can affect execution time, but every selected program
must still pass the same resource and access checks. We evaluate one
fixed policy on the RTX 5060 Ti. The balance between dispatch overhead
and parallelism may favor different thresholds on other devices or
for different alignments and transfer units.
\subsection{Using external and workgroup scratch together}
\label{sec:hybrid}
Which saved values must be visible outside a workgroup? This question
determines the amount of external scratch. A barrier can order the
lanes of one group, but it cannot make an array in that group's shared
memory accessible to another group. We use two levels of staging.
The outer level preserves values across groups. The inner level
allows the lanes of one group to read ahead before they write.

\paragraph{What Auto stages.}
In a tiled Move (Section~\ref{sec:gpu-tile}), a boundary word can be
overwritten by a different workgroup. The first dispatch therefore
saves it in the external buffer. The second dispatch fills an 8~KiB
shared stripe per workgroup from the managed array and, at a cut,
from those saved boundary words. A group reuses its stripe as it
advances. The stripe can be much smaller than the tile. The external
grant limits how many tile boundaries can be cut, whereas the shared
array limits how many bytes a group stages at once.

For example, shift 16,384 words right by one word in four tiles of
4,096 words each. Three external words (12~B) protect the tile ends.
Each group handles its tile in two stripes of 2,048 words, loading the
higher stripe first. Thus $W_D=16{,}384$ and $W_T=3$. The groups
also write 16,384 payload words into their shared stripes over the
move. Those local writes are real work even though the reported
amplification is only $1+3/16{,}384$. An untiled streaming shift can
use the same stripe with no external saves. Conversely, the independent
wave-copy shader needs neither a payload stripe nor a boundary save.
The shared address list for a Bands chain is metadata.

\paragraph{A separate experiment on the compressed DAG.}
The optional \emph{Hybrid} executor applies the same distinction to
cuts along a dependency path. It uses rank queries on the compressed
graph, so the words on either side of a cut need not be adjacent in
memory. This experiment uses the DAG directly. Auto in the 4~GB suite
does not select this executor.

Consider the cycle $x_0\to x_1\to\cdots\to x_{11}\to x_0$, where each
arrow sends the old source value to the destination. Split it into
two outer segments starting at $x_0$ and $x_6$. Each workgroup could
overwrite the other group's first source. A preliminary dispatch saves
both words externally. A device memory dependency orders those saves
before the movement dispatch. Each group now subdivides its segment
into three two-edge walks:
\[
\begin{array}{ccll}
\text{Group 0:}&x_0\to x_1\to x_2,&x_2\to x_3\to x_4,&x_4\to x_5\to x_6,\\
\text{Group 1:}&x_6\to x_7\to x_8,&x_8\to x_9\to x_{10},&x_{10}\to x_{11}\to x_0 .
\end{array}
\]
Group 0 loads the saved $x_0$ from external scratch and the original
$x_2,x_4$ from managed storage into its shared array. Group 1 does
the same for $x_6,x_8,x_{10}$. After a workgroup barrier, the first
walk carries the saved $x_0$ privately, reads the old $x_1$ before
replacing it, and writes that old value to $x_2$ without reading
$x_2$. Its neighbor already has the old $x_2$. This final store
without a read removes the race at every cut. A second barrier protects
reuse of the shared array. Six independent walks thus require only two
external saves and three shared words per group.

\paragraph{How the two budgets determine parallelism.}
For $q>1$ outer segments, a cycle requires $q$ external head saves.
An open path needs only $q-1$ because its original first source has
no incoming edge. An unsplit path or cycle needs no external save.
With $K_{\rm wg}$ shared word slots, a group divides an outer segment of length
$n$ into $\min(K_{\rm wg},n)$ inner segments, using nearly equal lengths.
For long segments, $q$ groups can therefore expose $qK_{\rm wg}$ inner walks.
The number running simultaneously also depends on available lanes and
resident workgroups. With no outer cuts, a single long cycle occupies
only one group regardless of its length. With only external cuts, each
additional parallel walk in a split cycle costs another external word.
The two-level scheme spends external space to reach more groups and
local space to distribute work inside each group.
\section{Relocation and copying on a GPU}
\label{sec:device}
How close can a relocation come to the time for one contiguous copy?
We compare the standalone Vulkan implementation with two controls.
\emph{Full} first saves every backing buffer, including gaps, then copies
the requested intervals from this snapshot to their final destinations.
\emph{Copy} performs only the first step. It leaves the original layout
unchanged. Full produces the same final destinations on an isolated input. Copy gives a reference
time for transferring the backing storage once.
Both controls read every gap outside $S\cup D$ and thus require
additional read access whenever such gaps exist. They are measured
on isolated buffers. The proposed Snapshot schedule saves only path
starts and needs no such permission. The trace experiments measure
relocation in isolation and do not measure overlap with inference.

\subsection{Workload and timing boundaries}
We ran the \texttt{large} suite on an NVIDIA GeForce RTX 5060 Ti with
16~GB of device memory and driver 595.112.07. The
\href{https://github.com/shibatch/inplace-interval-relocation/blob/bf446592995b509da7e7207fed9cbf55f6df696a/VULKAN_BENCHMARKS.md}{benchmark report}
and \href{https://github.com/shibatch/inplace-interval-relocation/tree/bf446592995b509da7e7207fed9cbf55f6df696a/vulkan}{Vulkan code}
at revision \texttt{bf44659299} give all timings, input construction and
reproduction commands. The
\href{https://github.com/shibatch/inplace-interval-relocation/blob/bf446592995b509da7e7207fed9cbf55f6df696a/README.md}{results table}
at the same revision lists the schedule and recorder selected by Auto
for all 29 cases. The automatic policy (\emph{Auto}) of
Section~\ref{sec:auto} selects a schedule and recorder with at most 1~MiB of external payload
scratch and $A_{\max}=2$. The grant applies to the entire operation. A tiled Move can
also use 8~KiB of shared payload storage per workgroup. The GPU
write ratios exclude these local stores and plan metadata.
Full and Copy can allocate a second set of backing buffers.

The 29 test cases target 4~GB ($4{,}000{,}000{,}000$ bytes) of moved
data each. Fixing this volume makes the cost of a given number of
transfers easier to compare across layouts. Rounding respects the
transfer unit and alignment of each family. The three layouts derived
from Vulformer traces retain the offset and length residues modulo 16.
Their sizes and path lengths can differ from those in
Section~\ref{sec:evaluation}. The scaled Fibonacci case retains the
block ratio approximately and uses coprime word counts. The lengths
are no longer consecutive Fibonacci numbers. Single cycle and Skew swap
give the same mapping at this size and were timed separately.

For each case we warmed up each method once and rotated the order over
three timed trials. We report the median for each phase. \emph{Plan}
includes command recording and, for Auto, planning and schedule selection.
\emph{Exec} starts at submission and ends when the completion fence
returns. Allocation, input restoration and verification against the
original data are outside both intervals. All methods use the same
region splitting rule for native copies (Section~\ref{sec:copycontrol}).

\subsection{Execution cost and the cost of preparing a plan}
Auto had a lower median Exec time than Full in all 29 cases. The ratio
of Full to Auto median Exec time ranged from $1.63$ to $4.11$, with a
median of $2.19$ across cases. The comparison includes the cost of
writing and reading Full's snapshot. A full snapshot can also copy bytes
that the relocation leaves untouched.

\begin{table}[!htbp]
\centering
\caption{Selected cases from the 4~GB suite on the RTX 5060 Ti. Times
are in ms. The last two columns count logical writes in decimal GB,
including repeated external scratch writes. Copy measures a single
snapshot. Waves denotes reverse waves. The suffix +B marks Bands
recording. Other rows use the standard recorder.}\label{tab:gpu-large}
\small
\setlength{\tabcolsep}{3pt}
\begin{tabular}{@{}llrrrrrrr@{}}
\toprule
&&\multicolumn{2}{c}{Plan}&\multicolumn{3}{c}{Exec}&\multicolumn{2}{c}{GB written}\\
\cmidrule(lr){3-4}\cmidrule(lr){5-7}\cmidrule(l){8-9}
Layout&Auto route&Auto&Full&Auto&Full&Copy&Auto&Copy\\
\midrule
Aligned 1024 & Reuse+B & 17.233 & 0.558 & 25.134 & 41.144 & 20.580 & 4.618 & 4.000 \\
Capture-109 & Waves+B & 1.431 & 0.327 & 20.609 & 44.114 & 23.523 & 4.000 & 4.602 \\
Capture-254 & Waves+B & 2.167 & 0.335 & 20.760 & 45.529 & 24.090 & 4.000 & 4.673 \\
Capture-261 & Waves+B & 1.814 & 0.364 & 20.706 & 44.732 & 23.898 & 4.000 & 4.678 \\
Coprime rotation & Snapshot & 2.741 & 0.293 & 20.339 & 83.503 & 20.604 & 6.000 & 4.000 \\
Disjoint copy & Waves & 0.294 & 0.295 & 20.338 & 61.208 & 40.639 & 4.000 & 8.000 \\
Equal swap & DAG & 0.476 & 0.286 & 21.690 & 41.107 & 20.586 & 4.000 & 4.000 \\
Near-equal swap & Snapshot & 2.742 & 0.264 & 20.362 & 61.806 & 20.531 & 6.000 & 4.000 \\
Random 1024 & Reuse+B & 26.790 & 0.595 & 28.722 & 77.062 & 20.590 & 4.605 & 4.000 \\
Skew swap & Snapshot & 0.297 & 0.287 & 21.062 & 84.153 & 20.578 & 4.001 & 4.000 \\
\bottomrule
\end{tabular}
\end{table}

\paragraph{Throughput relative to contiguous copying.}
We divide the bytes requested for relocation by Auto's median Exec time
and the bytes in the backing buffers by Copy's median Exec time.
This gives each method credit for its output exactly once, even when
Auto reuses scratch or Copy includes gaps. The ratio of these rates
had a median of 90.4\% across the 29 cases and reached at least 95\%
in 12. The three scaled Vulformer layouts reached 98.7--99.3\%.
For comparison, counting every logical write by Auto, including repeated
writes to scratch, raises the median ratio to 94.9\%. Extra writes can
increase this second rate without moving any more of the requested data.
Neither rate measures physical DRAM traffic.

\paragraph{Cost of preparing a plan.}
Preparation can change the ordering for a single use. In Aligned 1024
(Table~\ref{tab:gpu-large}), Auto saved 16.010~ms in execution but spent
16.675~ms more on preparation. Adding the two phase medians gives
42.367~ms for Auto and 41.702~ms for Full. This was the only reversal
by that calculation. A sum of phase medians need not equal the median
of the total time.

For a fixed mapping and unchanged buffers, suppose both methods
prepare their commands once and execute them $n$ times. Using the
phase medians above, the estimated total time for Auto minus that
for Full is $16.675-16.010n$~ms. Thus Auto first comes out ahead
at $n=2$, with an estimated 67.501~ms versus 82.846~ms for Full.
These are projections from separate phase timings. If each relocation
requires a new plan, the preparation cost recurs on every use.

\paragraph{What grouping saves.}
A separate control kept the logical writes fixed and replaced the chain
shader of Section~\ref{sec:auto} with individual native copies.
For Near-equal swap, the grouped program issued 1,907 chain dispatches
and three native copies. The alternative issued 5,724 copies.
Median Exec rose from 20.383 to 81.900~ms. For Coprime rotation it rose
from 20.311 to 89.221~ms. Each comparison used three timed trials after
one warm-up. The number of submissions also rose from two to six.
The control measures the combined cost of the changed commands and
submissions. It does not isolate the cost of a barrier.

\subsection{What changes when Bands records the same schedule?}
\label{sec:bands-results}
The preceding chain control replaces dependent copies with one shader
per chain. To test the next step, we use the repository's separate
\emph{selection} suite. It holds the scheduler fixed and alternates
the standard recorder with Auto over three timed trials after warm-up.
All rows in Table~\ref{tab:bands} triggered Bands. This earlier experiment
used the original input sizes, before the native tail and region-size
changes in Section~\ref{sec:copycontrol}. Its times include preparation
and execution. Comparisons are within a row. They cannot be combined
with the 4~GB Exec times in Table~\ref{tab:gpu-large}.

\begin{table}[!htbp]
\centering
\caption{Recorder selection at fixed schedule, 1~MiB scratch grant and
$A_{\max}=2$. Each pair gives Standard and Bands. Times are median
milliseconds from planning through fence completion. Commands count
native copy commands and compute dispatches. RTX denotes the RTX 5060 Ti
and Arc the Intel Arc A770.}
\label{tab:bands}
\small
\begin{tabular}{@{}llcrrrr@{}}
\toprule
&&&\multicolumn{2}{c}{Commands}&\multicolumn{2}{c}{Total time (ms)}\\
\cmidrule(lr){4-5}\cmidrule(l){6-7}
Layout&Schedule&GPU&Standard&Bands&Standard&Bands\\
\midrule
Random 1024 & Reuse & RTX & 6,478 & 7 & 58.815 & 41.649 \\
Random 1024 & Reuse & Arc & 7,581 & 7 & 104.416 & 69.216 \\
Gaps 64 & Waves & RTX & 496 & 496 & 12.637 & 9.985 \\
Gaps 64 & Waves & Arc & 9,033 & 496 & 65.381 & 17.118 \\
Capture-254 & Waves & RTX & 360 & 74 & 32.552 & 23.029 \\
Capture-254 & Waves & Arc & 3,132 & 74 & 71.050 & 47.144 \\
Capture-109 & Waves & RTX & 255 & 144 & 22.298 & 22.370 \\
Capture-109 & Waves & Arc & 1,802 & 144 & 51.227 & 31.174 \\
\bottomrule
\end{tabular}
\end{table}

Random 1024 shows the benefit of placing many independent rotations
in one grid. Thousands of commands become seven on either device.
The total time falls by about a third, far less than the command count,
because planning, descriptor construction and payload movement remain.
For Gaps 64 the 496 waves still require 496 successive steps. On Arc
the standard recorder issues many copies within a wave. Bands brings
the command count down to one per wave. On RTX both recorders already
use 496 commands, but one issues native copies and the other dispatches
a shader. The difference in time on RTX cannot be attributed to fewer
commands. Finally, on Capture-109 the RTX command count falls from
255 to 144 with essentially unchanged time. The count alone does not
predict the benefit of changing recorders.

\subsection{Why can relocation finish before Copy?}
Auto had a lower median Exec time than Copy in six cases. Four follow
directly from the different volumes. For Disjoint copy, Auto moved
4~GB while Copy saved both 4~GB buffers. The times differed by almost
exactly a factor of two. On the three scaled captures, reverse waves
moved 4~GB without external scratch. All three selected Bands for reverse waves. Its independent copy
shader copies directly without a shared payload stripe.
Copy also saved gaps and
destination-only ranges, writing 4.602--4.678~GB. Dividing each time by
its own write volume gives 5.15--5.19~ms/GB for Auto and
5.11--5.16~ms/GB for Copy. The relocation finished earlier even though
it took slightly longer per GB on each capture.

The other two cases moved every word. Near-equal swap and Coprime
rotation each wrote about 4~GB to the array and another 2~GB to scratch,
yet Auto finished 0.8\% and 1.3\% earlier than Copy, respectively.
The distinction between cumulative volume and live storage matters here.
Snapshot repeatedly writes the same scratch area of at most 1~MiB.
A scratch value written and consumed in cache contributes fully to $W_T$
even if the access never reaches device memory. The device reports a
32~MiB L2 cache. Reuse of this small working set could account for a low
cost per scratch access. We did not measure physical memory traffic or
cache hits. The three-trial Exec ranges overlap for Near-equal swap, and the
small timing differences do not establish a general bandwidth advantage.

\subsection{Controls for the copy reference and initial data placement}
\label{sec:copycontrol}
Two properties of the reference transfer had a large effect on the
comparison even at fixed source and destination offsets. We varied
the region list within one \texttt{vkCmdCopyBuffer} command with both
offsets fixed at 128~bytes.

\paragraph{Length of a native copy region.}
A single region of 64~MiB took 0.369~ms. Adding four bytes increased
the time to 1.088~ms. Describing the same transfer as a 64~MiB region
and a four-byte tail brought it back to 0.371~ms. These are medians of
nine timed trials. In a separate six-trial sweep, extending a single
region from $4$~GiB minus 16~bytes to exactly $4$~GiB increased the
median from 22.126 to 62.733~ms. Two 2~GiB regions covering the same
4~GiB took 21.942~ms. Accordingly, the large suite caps each native
region at 2~GiB and separates any final 4, 8 or 12 bytes from the
16-byte multiple. This rule applies to Auto, Copy and both phases of
Full. Splitting preserves byte volume and command count. These tests
identify sensitivity to region length on this driver without establishing
which internal transfer mechanism it uses. A split does not align an
unaligned destination. For instance, the second phase of Full in Skew
swap must still write the long block at a four-byte displacement. Thus
even two methods performing the same number of logical writes can face
different transfer costs.

\paragraph{Order of uploads.}
Before each timed operation we uploaded the input and an unrelated
128~MiB buffer, varying only their order. In Table~\ref{tab:gpu-order},
moving the input upload earlier increased Auto's execution time by
roughly 0.1~ms at 64~MiB, enough to remove its apparent advantage over
Copy. At 4~GiB ($2^{32}$ bytes), the increase was below 0.4\% for
both layouts. Copy finished first for either order at that size.
The order effect is consistent with a benefit from recently accessed
input. The unrelated upload does not guarantee cache eviction. This
test concerns the initial state of the input. It leaves open the cost
of repeatedly using a small scratch area during execution.

\begin{table}[!htbp]
\centering
\caption{Median Exec time (ms) by upload order. First and last refer
to the input upload relative to the unrelated upload. Each order used
16 timed trials at 64~MiB and six at 4~GiB per method. The size denotes
the shifted block. Skew swap exchanges it with one adjacent word.}
\label{tab:gpu-order}
\small
\begin{tabular}{@{}llrrrr@{}}
\toprule
&&\multicolumn{2}{c}{Auto}&\multicolumn{2}{c}{Copy}\\
\cmidrule(lr){3-4}\cmidrule(l){5-6}
Layout&Size&Last&First&Last&First\\
\midrule
Right shift by 16 B&64 MiB&0.266&0.371&0.370&0.370\\
Skew swap&64 MiB&0.302&0.399&0.373&0.371\\
\addlinespace
Right shift by 16 B&4 GiB&22.310&22.392&21.868&21.894\\
Skew swap&4 GiB&22.552&22.612&21.837&21.886\\
\bottomrule
\end{tabular}
\end{table}
\subsection{How much parallelism does a small external grant buy?}
\label{sec:hybrid-results}
We isolate the two levels of staging with the separate Hybrid DAG
experiment of Section~\ref{sec:hybrid}. Near-equal swap exchanges
$2^{24}+1$ and $2^{24}$ four-byte words, a single cycle of
$33{,}554{,}433$ words. This input is 128~MiB plus four bytes.
The 4~GB case in Table~\ref{tab:gpu-large} instead uses Auto and selects
Snapshot. The measurements below compare ways of traversing the same
DAG at the smaller size.

\begin{table}[!htbp]
\centering
\caption{Near-equal swap with different placements of saved heads.
External bytes are for the whole operation. Shared bytes are for one
movement workgroup. Group counts exclude the preliminary save dispatch.
Times are median milliseconds from planning through fence completion
on the RTX 5060 Ti and Arc A770.}
\label{tab:hybrid}
\small
\begin{tabular}{@{}lrrrrrr@{}}
\toprule
Executor & External B & Shared B/group & Groups & Walks & RTX & Arc\\
\midrule
External only & 4,096 & 0 & 8 & 1,024 & 54.820 & 173.917 \\
Shared only & 0 & 512 & 1 & 128 & 266.627 & 1,424.905 \\
Hybrid & 32 & 512 & 8 & 1,024 & 54.892 & 178.962 \\
Hybrid & 128 & 512 & 32 & 4,096 & 25.730 & 52.448 \\
Hybrid & 512 & 512 & 128 & 16,384 & 20.455 & 113.311 \\
Hybrid & 2,048 & 512 & 512 & 65,536 & 20.558 & 40.183 \\
Hybrid & 4,096 & 512 & 1,024 & 131,072 & 19.458 & 32.451 \\
\bottomrule
\end{tabular}
\end{table}

Each profile ran in a fresh process in randomized profile order, with
one initial trial followed by five repetitions. The external-only and
Hybrid profiles allowed $A\le 2$. All profiles wrote each managed
destination once. The shared-only profile used no external buffer.
In Table~\ref{tab:hybrid}, the external-only executor assigns one walk
to each lane. Hybrid instead assigns one outer segment to each group.
With 32~B externally and 512~B per group it exposes the same 1,024
walks as the 4~KiB external-only executor. Their RTX times are close.
The shared-only executor occupies one group and is slowest on both
devices.

At 512~B externally, Hybrid saves 128 heads for 128 groups. Each group
stages 128 heads locally, exposing 16,384 walks in total. The external
write charge is 128 words, giving
$A=1+128/33{,}554{,}433\simeq1.000003815$.
The 16,384 shared head stores are excluded. More external storage
need not reduce time monotonically, as the Arc results at 128 and
512~B show. The best measured time on both devices for this cycle
used the 4~KiB Hybrid grant. These figures characterize one long
cycle. A mapping with many independent paths may already expose
enough work without external cuts.

\section{Discussion}
\paragraph{Use and limits of the plan.}
The allocator must first fix the physical layout. Page remapping may eliminate some copies. Planning can dominate small one-shot moves. A fixed layout permits reuse of the program. Incremental planning remains open.

\paragraph{A cost model for the trade-off between transfers and writes.}
For an approximate execution time $\widehat t$, let $R_D$ and $R_T$ count managed and scratch reads in transfer units. Consider
\[
 \widehat t=\alpha C+\beta g(R_D+W_D)+\gamma g(R_T+W_T).
\]
Here $\alpha$ is the cost per transfer. On a GPU this term approximates the overhead only when the number of commands and synchronization points scales with $C$ (Section~\ref{sec:gpu}). $\beta$ and $\gamma$ are costs per byte for managed data and scratch. If reads and writes balance within each region and $\beta=\gamma$, the volume term is $2\beta gVA$. A reusable buffer may stay in cache or occupy explicitly managed local memory. When its traffic cost is small, the first two terms can serve as a rough guide. This approximation leaves the definition of $A$ unchanged.

For closed schedules with matched saves and restores, $R_D=W_D$. At unit managed amplification the leading volume term is then fixed at $2\beta gV$. A schedule saving $\Delta C$ transfers in exchange for $\Delta E_D$ extra managed writes is favored in this approximation when $\alpha\Delta C>2\beta g\Delta E_D$. We do not assume balanced traffic for every partial layout.

The coefficients depend on the memory system and access pattern. For example, a tile reused at one address may remain in cache, whereas successive tiles at distinct addresses can occupy many cache lines. The counts $C$, $W_D$ and $W_T$ alone cannot distinguish these cases. The inequality describes a trade-off between schedules without predicting their execution times.

On Random 1024, SCC-min needs 1,594 transfers but exceeds the scratch limit.
Reuse fits the limit with 80,351 instructions and 5,768 entry references.
A bound on payload scratch leaves the size of the plan unconstrained.

\section{Conclusion}
Complete reduction produces a plan with $P=O(R^2\log(1+L))$ records and $O(R\log(1+R)+P)$ construction time. Executing its cycles attains the minimum logical write amplification of one, including external scratch writes. Sequential execution of Cycle takes $\Theta(V)$ time including traversal
of the compressed plan (Lemma~\ref{lem:linear-execution}). The transfer count can still be large.

Snapshot spends additional scratch writes to move wider ranges while preserving one managed write per moved unit. Reuse can reduce the transfer count further by permitting provisional writes in the managed region. For equal blocks, widening the copies of an already emitted cycle group reduces the transfer count from 6,291,456 to 12,288. No active path remained to stage.

All three schedules confine managed accesses to the specified intervals.
This lets inference use disjoint ranges of the same pool during relocation. On a GPU, grouping dependent transfers by word offset can remove synchronization between commands while leaving all three counts $C$, $W_D$ and $W_T$ unchanged. On the three scaled trace layouts, the executor moved 4~GB without external scratch and took 5.15--5.19~ms per GB, close to the 5.11--5.16~ms per GB of a whole-buffer copy. Planning and recording can still reverse the execution-time advantage over full snapshot relocation for a single use. For a single long cycle, external saves can distribute work across groups while shared memory provides additional cuts inside each group. Predicting which feasible schedule will run fastest remains open.

\paragraph{Reproducibility and AI assistance.}
Appendix~\ref{app:sample} documents the bundled v30 implementation and tests. Sections~\ref{sec:evaluation} and~\ref{sec:device} link to the CPU sample and the measured Vulkan revision, respectively. \mbox{ChatGPT} assisted with the manuscript, algorithmic exposition, sample, tests and Lean formalization. Claude (Anthropic) reviewed drafts and suggested related work and presentation changes. The author is responsible for the final content.

\appendix
\section{Guide to the C++17 sample (v30)}
\label{app:sample}
The directory \texttt{sample/code/} contains the standalone v30 sample.
From that directory, run \texttt{make} and then \texttt{./example}.
The public types in \texttt{relocation.hpp} belong to namespace
\texttt{relocation}. A \texttt{Move} describes a request. A \texttt{Plan}
owns the compiled program $\Pi$ across executions. The internal
\texttt{Planner} holds the path graph for just one reduction stage.

\subsection{Planning and executing a relocation}
The declarations below show the public entry points used by
\texttt{example.cpp}. All offsets and sizes are in bytes.
\begin{verbatim}
    // Move
    Move(size_t from, size_t to, size_t length);

    // Plan
    static Plan fast(size_t bytes, const std::vector<Move>& moves,
                     size_t scratchBytes = 4096);
    size_t peakScratch() const;
    void execute(void* data, size_t bytes,
                 void* scratch = nullptr, size_t available = 0) const;
\end{verbatim}
The arguments of \texttt{Move} are $(s_i,d_i,\ell_i)$ in that order.
The first argument of \texttt{fast} is the extent of the entire managed
buffer, including gaps. The second is the list $\mathcal M$. The third
is the external scratch limit $K$ for byte-sized units. The call returns
a plan by value without reading the payload or retaining the input list.

Let $k$ be the result of \texttt{peakScratch()}. We have $0\le k\le K$. The caller supplies at
least $k$ bytes of scratch, disjoint from the data buffer. The plan
metadata and execution stack are separate. The first two arguments of
\texttt{execute} are the pointer $D$ and its buffer size, which must be
at least the planned extent. The last two are the pointer $T$ and its
capacity. They may be omitted when $k=0$. The same plan and scratch buffer can be reused for another array with the same layout.

\paragraph{Reproducing Section~1.}
The introduction sets $K=0$. With the namespace in scope the complete
sequence of calls is
\begin{verbatim}
    const std::vector<Move> moves{{0,3,2}, {2,0,2}};
    const Plan plan = Plan::fast(5, moves, 0);
    std::string data = "ABCDE";
    plan.execute(data.data(), data.size());
\end{verbatim}
The four transfers follow the path backward and produce \texttt{CDCAB}.
The first example in \texttt{example.cpp} uses the same requests with
the default limit. With \texttt{moves} as above and \texttt{data} reset
to \texttt{"ABCDE"}, replace the plan construction and execution by
\begin{verbatim}
    const Plan plan = Plan::fast(5, moves);
    std::vector<unsigned char> scratch(plan.peakScratch());
    plan.execute(data.data(), data.size(),
                 scratch.data(), scratch.size());
\end{verbatim}
All five positions fit in the terminal snapshot, including the start of
the virtual return edge. Three saves cover the two real source ranges
and the one virtual source. Two copies deliver the real ranges from
scratch. The virtual store is skipped. Thus the program uses five bytes
of scratch and five transfers. Both programs write the same four
managed bytes and leave position~2 unchanged. The file
\texttt{sample/appendix\_check.cpp} checks both cases.

\subsection{Representations and reduction}
The sample uses zero-based indices. The lower-level constructor in the next subsection also supports units larger than a byte. Multiply coordinates
in transfer units by $g$ before constructing a \texttt{Move}. The fifth
argument of this constructor specifies $g$. The constructor rounds the scratch
budget down to a multiple of $g$.
\begin{center}
\small
\begin{tabular}{@{}ll@{}}
\toprule
Object in Section~\ref{sec:representation} & Representation in the sample\\
\midrule
$\leaf,\cat,\rep$ & \texttt{Path}, \texttt{Path::concat}, \texttt{Path::repeated}\\
Group $(z,w,p)$ & \texttt{Band} holds $p,w$. The root's \texttt{source()} gives $z$.\\
Closed groups and open roots & \texttt{Planner::cycles()} and \texttt{remaining()}\\
Move, sequence and loop & \texttt{Instruction::copy}, \texttt{sequence}, \texttt{repeat}\\
Program and entry order & \texttt{Plan::instructions()} and \texttt{entries()}\\
\bottomrule
\end{tabular}
\end{center}

Before the first stage, \texttt{normalizeInput} in \texttt{mapping.cpp} validates both rows and merges adjacent translations as in Section~4.1. 

Start in \texttt{planner.cpp} at \texttt{Planner::planRelocation}.
The numbered comments follow Figure~\ref{fig:algorithm}. The argument
\texttt{threshold} is $H$ and \texttt{active\_} holds the sum $n$.
The reduction results remain in the stage object.
\begin{description}
\item[Step 1.] \texttt{completeMapping} in \texttt{mapping.cpp} appends
virtual moves. \texttt{Row::build} orders the same label indices twice.
Both rows refer to a common band for each label.
\item[Step 2.] \texttt{initialize} uses the current real move count to
distinguish real leaves from virtual ones. In \texttt{path.hpp},
\texttt{edges()} and \texttt{holes()} give the total and virtual edge
counts of an expanded path.
\item[Step 3a.] \texttt{emitCycle} records the closed band and removes
the label from both orders.
\item[Step 3b.] \texttt{merge} retains label $b$ and constructs
$\cat(p_b,p_a)$ before removing $a$.
\item[Step 3c.] \texttt{contractPhase} obtains the pass width from
\texttt{Row::suffixWidth}. The helper \texttt{extend} joins shifted
occurrences of the winning path to the losing path in the appropriate order.
\item[Step 4.] \texttt{remaining()} lists the surviving bands. The caller
can read them without copying the graph.
\end{description}

\subsection{Checkpoints and compilation}
The \texttt{Plan} constructor in \texttt{plan.cpp} implements
\textsc{BuildPlan} in Figure~\ref{fig:stages}. Its arguments after
\texttt{bytes} and \texttt{moves} specify the scratch budget in bytes,
the intermediate thresholds in bytes, the unit size $g$, the path
selection policy and the loop blocking flag. The default unit is one
byte. At each stage \texttt{Planner::planRelocation} implements
Figure~\ref{fig:algorithm} and \texttt{Compiler::compile} appends the
corresponding instructions. After an intermediate stage,
\texttt{Planner::residual} supplies the next list of endpoint translations.

\paragraph{How the public entry point sets the thresholds.}
In \texttt{relocation.hpp}, \texttt{Plan::fast} calls this constructor
with $g=1$, \texttt{Policy::PreferWaves} and blocking enabled.
For $K>0$ the candidate list for $\mathcal H$ is
$[4194304,262144,32768]$ bytes. Retain only entries strictly greater
than $K$. For example, $K=65536$ leaves the first two thresholds,
followed by the terminal stage at $65536$ if work remains.
For $K=0$ the constructor discards all intermediate thresholds.

On a closed layout, the default limit of 4096 bytes therefore gives
the Reuse configuration below. On a partial layout the planner sets
$H=K$ immediately. After Step~4, \texttt{tryWaves} may replace the
stage by the backward rounds of Section~\ref{sec:wave}. The routine
skips the search when the destination-only volume fits in one private
word, as in the opening example. Otherwise it accepts the replacement
only on full coverage. If the original stage is retained, it uses the
terminal schedule at $K$.

\paragraph{Reproducing the controlled comparisons.}
Section~8 varies the schedule explicitly. These calls use the
constructor's default policy, \texttt{Policy::FirstReturn}, which
disables the optional backward rounds.
\begin{verbatim}
    Plan cycle(bytes, moves);
    Plan snapshot(bytes, moves, 4096);
    Plan reuse(bytes, moves, 4096, {4194304, 262144, 32768});
\end{verbatim}
The first call sets $K=0$, the second sets $\mathcal H$ empty and
the third supplies all three intermediate thresholds for closed inputs.
The unblocked comparison sets the last constructor argument to
\texttt{false}, disabling loop blocking and widest-first ordering.
Wide cycle saves still follow \texttt{cycleStep}.

\subsection{From a stage to a running program}
\label{sec:replay}
The method \texttt{Plan::Compiler::compile} chooses how to execute each
root of a stage. Here $s$ is the result of one reduction, $U$ lists its
open bands, and each pair $(p,w)$ gives a path index and a width in
bytes. The flag \texttt{blocking} enables loop blocking.
The pseudocode follows \texttt{compiler.cpp}.
The flag \texttt{terminal} is true for partial layouts and at $H=K$.
Each emission appends an entry to the plan.
\begin{center}
\begin{minipage}{.96\linewidth}
\hrule\medskip
\textbf{Compile}$(s,\mathit{terminal})$\hfill\texttt{compiler.cpp}\par
\small
\begin{tabbing}
\hspace{1.4em}\=\hspace{1.4em}\=\hspace{1.4em}\=\kill
$U\gets s.\texttt{remaining}()$\\
\textbf{if} terminal and blocking and $U\ne\varnothing$ \textbf{then} put a widest band first\\
\texttt{annotate}$(U,\mathit{terminal})$ \quad $\triangleright$ widths and available scratch at shared nodes\\
Emit the copies in $s.\texttt{waveCopies}()$ in order.\\
\textbf{for each} band $(p,w)$ in $s.\texttt{cycles}()$ \textbf{do}\\
\>\textbf{if} $p$ has no virtual edge \textbf{then} \texttt{slices}$((p,w),\mathrm{true})$\\
\>\textbf{else}\\
\>\>$j\gets s.\texttt{firstVirtual}(p)$\\
\>\>Emit \texttt{window}$(p,w,0,j)$ then \texttt{window}$(p,w,j+1,e(p))$.\\
\textbf{if} not terminal \textbf{then}\\
\>\textbf{for each} $(p,w)$ in $U$ with $e(p)>1$ \textbf{do} \texttt{slices}$((p,w),\mathrm{false})$\\
\textbf{if} terminal \textbf{then} \texttt{snapshot}$(U)$
\end{tabbing}
\hrule
\end{minipage}
\end{center}

Here $e(p)$ counts all edges including virtual ones. The helper
\texttt{window} emits the half-open edge range in reverse, skipping virtual
stores. Its call to \texttt{full} handles complete subtrees.
The two modes of \texttt{slices} differ in which value must survive.
A closed cycle saves the first source and restores it to the first destination.
An intermediate path saves the last source and restores it to the start.
For the path $A\to B\to C$ in Section~7.1, this leaves the old value of $B$ at $A$,
ready for the residual move $A\to C$.

\paragraph{Replaying the same entries.}
In \texttt{execute.cpp}, \texttt{Plan::execute} calls
\texttt{Interpreter::range} on the entire entry list. For each root,
\texttt{run} pushes the second child of a sequence before the first on
a last-in, first-out stack. The mathematical call $a(D+x,T)$ in Section~\ref{sec:compile} is
implemented by keeping the original array pointer and carrying $x$ in
a frame. Only managed operands receive that displacement. Thus the
same instruction index can serve every iteration.
A repeat frame carries its iteration index,
payload displacement and width. A copy resolves the address spaces and
calls \texttt{std::memmove} in the standard build.

\paragraph{Recognizing a repeated chain.}
In \texttt{blocking.cpp} the method \texttt{repetitions} can emit a
reverse loop or a tiled program. It calls \texttt{blocked} to try a wider
tile. The probe allows at most 16 moves and 64 instruction visits. It reads a short sequence with \texttt{Chain::read} and
checks dependencies with \texttt{Chain::fits}. A failed check leaves the
reverse loop intact.

\paragraph{Inspecting a plan.}
The constructor calls \texttt{Plan::measure} after compiling all stages.
The count \texttt{records()} includes the planning records across stages.
For complete first-return reduction it equals $P$. The lengths of
\texttt{instructions()} and \texttt{entries()} give $J$ and $N_{\rm entry}$.
The method \texttt{transfers()} gives $C$, including all repetitions.
For the equal exchange in Section~\ref{sec:representation}, the only
entry is instruction~6. Its body, instruction~5, sequences the save
with instruction~4, which combines a width-bound copy and the restore.
Thus seven instructions specify all 12,288 transfers.
The counters \texttt{movedBytes()}, \texttt{managedWrites()} and
\texttt{scratchWrites()} give $gV$, $gW_D$ and $gW_T$.
The ratios \texttt{managedWA()} and \texttt{inclusiveWA()} give $A_D$
and $A$ for $V>0$. The scratch requirement \texttt{peakScratch()}
can be much smaller than cumulative scratch writes.

\subsection{Reproduction and checks}
From \texttt{sample/}, run \texttt{sh check.sh} to build the v30 sample,
run both opening examples and verify the intermediate-stage merge counts. The tests compare 20,000 seeded random layouts with
out-of-place results. On small layouts the independent interpreter in
\texttt{tests.cpp} checks the program and counters. The script also
compares seven structural tables in comma-separated value (CSV) files with the supplied reference tables.
The counting build of \texttt{benchmark.cpp} compares the ordered
transfers of Equal swap on the same buffers and checks all nine adjacent
exchange runs against the expected payload.

\subsection{Reconstructing the evaluation layouts}
\label{app:inputs}
The ten synthetic interval lists in \texttt{synthetic\_inputs/} use the
definitions in Section~8.1. The four deterministic adjacent swaps and
Three blocks consume no random draws. For the remaining five layouts use
one Python \texttt{random.Random} instance seeded with 20261224. Visit
Random 16, 64, 256, 1024 and then Gaps 64 without resetting the generator.
In each case draw all lengths with \texttt{randint(2**15, 2**20)} in
source order. Shuffle the list of indices initially in increasing order
using the same generator. For Gaps 64 draw the 64 source gaps first and
then the 64 destination gaps using \texttt{randrange(2**14)}.
The generator in \texttt{code/bench/} performs these steps.
The script \texttt{fixtures.py} checks each triple against the archived
lists and streams the inputs to \texttt{benchmark.cpp}.
For Coprime the two triples follow directly from $X(a,b)$.

\paragraph{Captured inputs.}
The files in \texttt{pressure\_inputs/} retain the original pool identifiers.
The header gives the number of pools, one historical scratch capacity
per pool and the move count. The replay ignores those historical
capacities. The common unit $g$ is the greatest power of two dividing
every source offset, destination offset and length.
\begin{center}
\small
\begin{tabular}{@{}llrr@{}}
\toprule
Layout & File & Moves & $g$ (bytes)\\
\midrule
Capture-254 & \texttt{pressure-585.moves} & 254 & 4\\
Capture-261 & \texttt{pressure-498.moves} & 261 & 8\\
Capture-109 & \texttt{pressure-405.moves} & 109 & 16\\
\bottomrule
\end{tabular}
\end{center}
Each record $(p_s,s,p_d,d,\ell)$ specifies the source pool and offset,
destination pool and offset, and length. Choose the smallest power of two
$F$ strictly greater than the largest end offset in any pool. In transfer
units the resulting triple is
\[
  \bigl((p_s F+s)/g,\ (p_d F+d)/g,\ \ell/g\bigr).
\]
The first record of Capture-254 is
$(0,0,3,1240520704,143728640)$. Thus its source begins at the start of
pool 0 and its destination lies in pool 3. The embedding separates
different pools while preserving every overlap within each pool.
No allocator history is needed to replay these requests.

\section{How the Lean proofs relate to the paper}
\label{app:lean}
The Lean~4 development checks the main arguments of Sections~5--7
using separate models for the order of moves, the cost of reduction
and the execution of compiled blocks. The designated repository for the Lean
sources and the sample implementation is
\begin{center}
\url{https://github.com/shibatch/inplace-interval-relocation}
\end{center}
With Lean~4.19.0, run \texttt{lake build} in the proof project and then
\texttt{lake env lean Audit.lean} to inspect theorem statements and
axiom dependencies. The audit file gives the fully qualified names.

\paragraph{Reduction and execution (Lemma~1 and Theorem~1).}
In the correctness proof, an interval path of width $w$ denotes $w$ unit paths. The relation
\texttt{Trace} records row splices and emissions.
\texttt{lemma1\_rows} and \texttt{first\_return} show that active paths
and emitted cycles partition the completed edges and that an active
path has no surviving vertex in its interior.
\texttt{batched\_equals\_elementary} compares the ordered edges of a
repeated slice with those of successive elementary updates.
Given a valid completion and a trace ending in the specified cycle
groups, \texttt{main\_guarantee} checks the values delivered, the store
targets, the write count and the lower bound for a fixed layout.

\paragraph{Termination, size and scaling (Theorem~2 and Lemma~2).}
The relation \texttt{Schedule} keeps both label orders.
\texttt{terminal\_iff} shows that a reachable state has no successor
exactly when both rows are empty, and \texttt{termination} bounds every branch.
For the size proof, \texttt{project} derives the condition on successive
winners used in Section~5.4. Lean replaces logarithms by an integer
invariant. Let $s$ count strict phases, $d$ count merges and emissions,
and $q$ be the last residual width, reset to one initially and after
each deletion. For $L>0$ put $B=2^{1+\lfloor\log_2 L\rfloor}$.
With $M$ initial labels, the invariant is
\[
  2^s\Bigl(\prod_{i\ \mathrm{active}}\ell_i\Bigr)^2
       \le B^{2M+d}q .
\]
For a winner of width $W_0$ leaving residual $r$, the bound
$q+r\le W_0$ implies $2qr\le W_0^2$, which offsets the factor of two
when $s$ increases and $r$ replaces $q$. The resulting bound in
\texttt{theorem2\_rows} has the same asymptotic order. For scaling, \texttt{lemma2} constructs the
corresponding run with the same reduction choices. Separate lemmas
check normalization, virtual moves, child references and annotations.

\paragraph{Traversal (Theorem~3 and Lemma~3).}
\texttt{theorem3\_rows} connects the height bound to indexed rank queries
and the stack traversal. The proof of \texttt{DFS.dfs} tracks both the
remaining output and the potential $\Psi$ of Section~5.6.
For complete execution, \texttt{History} counts occurrences of shared
nodes with lane multiplicities. Given such a construction history,
\texttt{lemma3\_arena} bounds replay work and stack depth. Its cost
model starts after compilation, as does Lemma~3.

\paragraph{Bounded scratch (Theorems~4 and~5).}
\texttt{theorem4} counts every saved start, including virtual sources.
\texttt{slice\_independence} compares different partitions and orders
of the same lanes. \texttt{theorem5} composes the rotations with the
residual permutation and final snapshot. It bounds cumulative scratch
writes separately from peak capacity. The proof applies to any legal
cut meeting the capacity bound. The arithmetic for stopping a batch
at the first eligible pass is checked separately by
\texttt{first\_boundary}.

\paragraph{Compilation and optimization (Theorem~6 and Sections~7.4--7.5).}
\texttt{theorem6} assumes a valid correspondence between the stage
trace, indexed templates and their lane invocations. It proves the
relocation property and bounds stored records and generation work.
The local fusion proof compares overlapping translations with a single
move. For recognized chains, \texttt{loop\_ok} compares the full tiled
loop with its scalar execution and proves preservation of protected
scratch, given the free intervals at the call sites.
On a topologically numbered program, \texttt{measure\_eq} and
\texttt{peak\_exact} compare static counts and scratch extent with
recursive invocation semantics. \texttt{fixed} and \texttt{mixed}
characterize the widths that actually reach a shared node.

\paragraph{Scope.}
The proofs assume the stated interfaces between models. They do not
establish end-to-end refinement from input intervals to machine code,
or verify the C++ and Vulkan implementations or GPU synchronization.

\end{document}